\documentclass[lettersize,journal]{IEEEtran}
\usepackage{amsmath,amssymb,amsthm,mathtools}

\usepackage{algorithm}
\makeatletter
\let\dqc@ruled\fs@ruled
\def\fs@ruled{\dqc@ruled\let\dqc@pre\@fs@pre\def\@fs@pre{\vskip 4pt\dqc@pre}}
\makeatother
\usepackage{algpseudocode}
\usepackage{booktabs,tabularx,array}
\usepackage{cite}
\usepackage{microtype}
\usepackage{graphicx}
\usepackage{placeins}
\usepackage{tikz}
\usetikzlibrary{positioning,arrows.meta}
\usepackage{url}
\usepackage[hidelinks]{hyperref}
\newcommand{\Q}{\mathcal Q}\newcommand{\G}{\mathcal G}\newcommand{\U}{\mathcal U}\newcommand{\T}{\mathcal T}\newcommand{\Pcal}{\mathcal P}
\newcommand{\Ind}[1]{\mathbf 1\!\left[#1\right]}
\newtheorem{definition}{Definition}
\newtheorem{problem}{Problem}
\newtheorem{proposition}{Proposition}
\newtheorem{theorem}{Theorem}

\title{DQC-SMT: SMT-Based Optimization and Formal Verification for Distributed Quantum Computing}
\author{Luan V. Nguyen and Hui Zhong%
\thanks{Luan V. Nguyen \textit{(Corresponding author)} is with the Department of Computer Science, University of Dayton, Dayton, OH, USA (e-mail: lnguyen1@udayton.edu).}%
\thanks{Hui Zhong is with the Department of Computer Science and Software Engineering, Miami University, Oxford, OH, USA (e-mail: zhongh7@miamioh.edu).}}
\makeatletter
\def\@IEEENORMtitlevspace{1.35\baselineskip}
\def\@IEEEMINtitlevspace{1.1\baselineskip}
\def\subsection{\@startsection{subsection}{2}{\z@}{1.8ex plus .5ex minus .5ex}{.4ex plus .2ex}{\normalfont\normalsize\itshape}}
\def\ps@dqcfooter{\def\@oddhead{}\def\@evenhead{}\def\@oddfoot{\hfil\normalfont\thepage\hfil}\let\@evenfoot\@oddfoot}
\makeatother
\begin{document}
\addtolength{\textheight}{12pt}
\setlength{\textfloatsep}{5pt plus 1pt minus 1pt}
\setlength{\dbltextfloatsep}{5pt plus 1pt minus 1pt}
\setlength{\dblfloatsep}{4pt plus 1pt minus 1pt}
\setlength{\intextsep}{5pt plus 1pt minus 1pt}
\maketitle\pagestyle{dqcfooter}\thispagestyle{dqcfooter}
\begin{abstract}
In this paper, we propose DQC-SMT, a satisfiability modulo theories (SMT) framework for joint constrained optimization and formal verification in distributed quantum computing (DQC). The proposed SMT encoding captures qubit placement, gate scheduling, gate dependencies, communication costs, and resource constraints under just-in-time entanglement generation. Based on this encoding, we develop an optimization algorithm for jointly determining qubit placement and gate scheduling and a formal verification algorithm supporting feasibility checking, property verification, and optimality checking. We establish the soundness and completeness of the encoding and implement the framework using the Z3 SMT solver. Experiments demonstrate faster optimization and lower peak process memory, with identical objectives on jointly optimal instances. The scalability analysis shows smaller encodings, higher optimal completion rates, and tighter objective bounds as circuit size increases. Formal verification experiments demonstrate the applicability of the same SMT encoding to various individual and combined requirements, including qubit placement, gate execution deadlines, dependency latency, and communication cost bounds. Through communication cost verification, we demonstrate the ability of DQC-SMT to generate and visualize counterexamples, identify property violations, and establish formal guarantees through additional requirements.
\end{abstract}
\section{Introduction}
The limited computational capacity of individual quantum processing units (QPUs) limits the execution of large-scale quantum circuits \cite{preskill2018}. Distributed quantum computing (DQC) addresses this limitation by distributing quantum circuits across interconnected QPUs \cite{beals2013,caleffi2024,cacciapuoti2020,vanmeter2016,wehner2018}. However, remote gate execution requires shared entanglement, typically as Einstein--Podolsky--Rosen (EPR) pairs, introducing additional communication costs and resource constraints. Efficient distributed execution requires jointly optimizing logical-qubit placement and gate scheduling under circuit dependencies, computational capacity, and communication-resource constraints. Existing DQC optimization approaches \cite{uniq,autocomm2022,qucomm2023,andres2019} focus on finding efficient executions, but an optimal execution alone cannot establish whether desired properties, such as communication cost bounds, hold across all feasible executions or identify conflicting execution requirements. Formal verification addresses these limitations by establishing property guarantees, generating counterexamples that demonstrate property violations, and identifying conflicting requirements \cite{clarke1999,biere1999,barrett2009}. These challenges motivate the research question: \emph{How can distributed quantum circuit execution be efficiently optimized and formally verified within a unified mathematical framework?}

In this paper, we propose DQC-SMT, a satisfiability modulo theories (SMT) framework for joint optimization and formal verification of distributed quantum circuits. SMT determines the satisfiability of logical formulas involving variables and constraints over mathematical theories, such as integer arithmetic \cite{barrett2009}. The proposed SMT encoding represents logical-qubit placement and gate scheduling as integer decision variables and expresses circuit dependencies, computational capacity, and communication-resource limitations as logical and arithmetic constraints. Under just-in-time (JIT) EPR generation \cite{uniq}, remote gate execution, communication costs, and communication-qubit occupancy are derived directly from placement and scheduling decisions, eliminating explicit EPR inventory variables and requiring only a linear number of independent decision variables in the circuit size. We establish the soundness and completeness of the encoding with respect to the distributed execution model.

Based on this encoding, we develop an incremental SMT-based optimization algorithm that jointly determines logical-qubit placement and gate scheduling while minimizing scheduling and communication costs. The proposed algorithm transforms the optimization problem into a sequence of satisfiability queries with progressively refined objective bounds. Satisfiable queries provide feasible executions and upper bounds, while unsatisfiable queries establish tighter lower bounds on the optimal objective value. The algorithm establishes global optimality when the bounds converge or returns the best feasible execution found and its objective bounds if the time limit is reached and a feasible execution has been identified.

Beyond optimization, the same SMT encoding enables formal reasoning over all feasible distributed executions. We develop a formal verification algorithm supporting feasibility checking of combined requirements, property verification through proofs or counterexamples, and optimality checking of feasible executions. Unsatisfiable cores identify conflicting requirements, enabling systematic analysis and refinement without reformulating the execution model. We establish the correctness of both algorithms.

We implement DQC-SMT using the Z3 SMT solver \cite{z3} and evaluate its computational efficiency, scalability, and formal verification capabilities. Compared with a CP-SAT implementation of UNIQ \cite{uniq}, DQC-SMT achieves a median speedup of $3.70\times$ and a median peak process memory reduction of 41.32\% across 35 paired benchmark instances. In the scalability experiments, DQC-SMT establishes optimality for 32 of 45 instances, compared with 18 for UNIQ, and achieves an 88.92\% reduction in the median relative optimality gap (i.e., a bound on how far the obtained solution may be from the optimum) for 50-qubit circuits. Formal verification experiments demonstrate that DQC-SMT can identify conflicting placement and timing requirements, verify the optimality of candidate executions, and generate counterexamples to specified execution properties. Formal verification establishes communication cost bounds across all feasible executions under additional qubit placement requirements, without requiring optimization.

The contributions of this paper are as follows:
\begin{itemize}
\item An SMT encoding that captures logical-qubit placement, gate scheduling, circuit dependencies, and computational and communication-resource constraints, with formal proofs of encoding soundness and completeness.
\item An SMT-based optimization algorithm for jointly determining logical-qubit placement and gate scheduling while minimizing scheduling and communication costs.
\item A formal verification algorithm supporting feasibility checking, property verification across all feasible executions, and optimality checking, with counterexample generation and identification of conflicting requirements, and formal proofs of the correctness of property verification and optimality checking.
\item A Z3 implementation and comprehensive experimental evaluation demonstrating computational efficiency, scalability, and formal verification capabilities.
\end{itemize}

\section{Related Work}
Distributed quantum computing enables the execution of large quantum circuits across interconnected QPUs through shared entanglement and quantum communication \cite{beals2013,vanmeter2016,cacciapuoti2020}. A recent survey examines distributed quantum architectures, circuit partitioning, communication protocols, and resource management challenges \cite{caleffi2024}. Quantum teleportation and nonlocal gate protocols provide the foundations for executing quantum operations across spatially separated QPUs \cite{bennett1993,eisert2000}. Building on these foundations, DQC-SMT captures the interdependencies among logical-qubit placement, gate scheduling, and communication resource availability through a unified mathematical formulation that supports optimization and formal verification.

Existing approaches to distributed quantum circuit optimization address communication costs, modular compilation, circuit partitioning, qubit allocation, and resource-constrained scheduling \cite{autocomm2022,qucomm2023,ferrari2023,andres2019,mao2023,liu2025,luo2024}. Among these approaches, UNIQ jointly optimizes logical-qubit placement, gate scheduling, and EPR generation using nonlinear integer programming and establishes that JIT EPR generation preserves the optimal objective value under its specified execution assumptions \cite{uniq}. In contrast, DQC-SMT introduces a compact SMT encoding of the joint optimization problem, deriving communication resource utilization directly from qubit placement and gate scheduling under the JIT entanglement generation model. Beyond optimization, the same encoding enables formal reasoning over feasible executions, including property verification, counterexample generation, optimality checking, and identification of conflicting requirements.

Formal methods have been applied to quantum circuit mapping \cite{zulehner2019,tan2021}, distributed quantum circuit analysis \cite{qcalloy}, quantum program verification, verified circuit optimization, and circuit equivalence checking \cite{ying2012,voqc2023,sander2025}. Constraint programming and SAT-based solving provide complementary foundations for discrete optimization \cite{rossi2006,een2003}. Model checking and satisfiability-based verification provide established techniques for property verification and counterexample generation \cite{clarke1999,biere1999}, while SMT and optimization modulo theories enable reasoning and optimization over logical and arithmetic constraints \cite{barrett2009,nuz2015}. Complementary to existing formal methods for quantum software, DQC-SMT focuses on verifying architectural, temporal, and resource requirements of distributed quantum circuit execution. Its unified formulation supports reasoning about individual executions and properties that must hold across all feasible executions.

\section{System Model and Problem Statement}
\subsection{Circuit and Architecture}
Let the quantum circuit be a tuple
\begin{equation}\label{eq:circuit}
\mathcal C=(\Q,\G,\Pcal),\qquad \Pcal\subseteq\G\times\G,
\end{equation}
where $\Q$ is a finite set of logical qubits, $\G$ is a finite set of two-qubit CNOT gates, and $\Pcal$ is an acyclic precedence relation. For each gate $g\in\G$, let $i_g,j_g\in\Q$ denote its control and target qubits, respectively, with $i_g\ne j_g$. An edge $(g',g)\in\Pcal$ requires $g'$ to execute strictly before $g$. The precedence relation includes edges between consecutive gates acting on each logical qubit, ensuring that gates sharing a qubit execute in their original circuit order.

The distributed architecture is
\begin{equation}\label{eq:arch}
\mathcal A=(\U,\mathrm{Cap},E,C),
\end{equation}
where $\U$ is the finite QPU set. Each $u\in\U$ has computational capacity $\mathrm{Cap}_u\in\mathbb Z_{\ge0}$ and communication-qubit capacity $E_u\in\mathbb Z_{\ge0}$. Let $C_{u,v}\in\mathbb Z_{\ge0}$ denote the fixed communication cost of executing a gate whose control and target qubits are placed on QPUs $u$ and $v$, respectively, with $C_{u,u}=0$.

For an execution time horizon of $H$ slots, the set of available execution slots is
\begin{equation}\label{eq:horizon}
\T=\{1,2,\ldots,H\},\qquad H\in\mathbb Z_{>0}.
\end{equation}
Every gate occupies one discrete execution slot. Gates may execute concurrently provided that all precedence and resource constraints are satisfied.

\subsection{Execution Model and Objective Function}
A distributed quantum circuit execution is determined by a static logical-qubit placement $p:\Q\to\U$ and a gate schedule $\tau:\G\to\T$. For each $q\in\Q$, $p_q$ denotes its assigned QPU, and for each $g\in\G$, $\tau_g$ denotes its execution slot.

A gate $g$ is \emph{local} if $p_{i_g}=p_{j_g}$ and \emph{remote} otherwise. Each remote gate requires one end-to-end EPR pair and occupies one communication qubit at each endpoint QPU during its execution slot. Under the JIT entanglement generation model \cite{uniq}, the required pair is generated and consumed in the same slot.

Given fixed weights $\alpha,\beta\in\mathbb Z_{\ge0}$, the objective function is
\begin{equation}\label{eq:objective}
J(p,\tau)=\alpha\sum_{g\in\G}\tau_g
+\beta\sum_{g\in\G}C_{p_{i_g},p_{j_g}}.
\end{equation}
The first term represents the weighted sum of gate execution slots, and the second term represents the weighted total communication cost.

\subsection{Problem Statement}
Given a DQC instance $\mathcal I=(\mathcal C,\mathcal A,H,\alpha,\beta)$, let $\Phi_{\mathrm{SMT}}$ denote the SMT encoding of its execution constraints, constructed in Section IV. A distributed execution may also be subject to additional requirements, such as placement restrictions and gate deadlines. Let $\mathcal R=\{\varphi_1,\ldots,\varphi_r\}$ be a possibly empty set of such requirements and let $\Phi_{\mathcal R}=\bigwedge_{\varphi\in\mathcal R}\varphi$, with $\Phi_{\mathcal R}=\top$ when $\mathcal R=\emptyset$. The extended execution formula is
\begin{equation}\label{eq:extended}
\Phi_{\mathrm{ext}}=\Phi_{\mathrm{SMT}}\land\Phi_{\mathcal R}.
\end{equation}
Each satisfying assignment of $\Phi_{\mathrm{ext}}$ represents a feasible distributed execution of $\mathcal I$ satisfying all execution constraints and additional requirements in $\mathcal R$. We define two problems.

\begin{problem}[Joint Constrained Optimization]\label{prob:optimization}
Given a DQC instance $\mathcal I$ and additional requirements $\mathcal R$, determine an optimal logical-qubit placement $p^*$ and gate schedule $\tau^*$ that solve
\begin{equation}\label{eq:problemopt}
\min_{p,\tau} J(p,\tau)\quad\text{s.t. }\Phi_{\mathrm{ext}},
\end{equation}
where $J$ is defined in \eqref{eq:objective}. The optimal objective value is $J^*=J(p^*,\tau^*)$ for a feasible instance; otherwise, establish infeasibility.
\end{problem}

We consider three verification modes $m\in\{\textsc{feasibility},\textsc{property},\textsc{optimality}\}$:
\begin{itemize}
\item \textsc{Feasibility}: determine whether an execution satisfying $\Phi_{\mathrm{ext}}$ exists.
\item \textsc{Property}: given a property $\psi$, determine whether it holds for all executions satisfying $\Phi_{\mathrm{ext}}$.
\item \textsc{Optimality}: given a feasible candidate $(\hat p,\hat\tau)$ with value $\hat J=J(\hat p,\hat\tau)$, determine whether it is optimal.
\end{itemize}

\begin{problem}[Formal Verification]\label{prob:verification}
Given a DQC instance $\mathcal I$, additional requirements $\mathcal R$, verification mode $m$, and the applicable parameters $\psi$ or $\hat J$, determine the satisfiability of $\Phi_{\mathrm{ext}}\land\chi$, where the verification condition is
\begin{equation}\label{eq:problemquery}
\chi=
\begin{cases}
\top, & m=\textsc{feasibility},\\
\neg\psi, & m=\textsc{property},\\
J(p,\tau)<\hat J, & m=\textsc{optimality}.
\end{cases}
\end{equation}
The verification result is $(s,\mathcal E)$, where $s$ is the satisfiability status and $\mathcal E$ is the supporting evidence.
\end{problem}

The verification result consists of a status $s\in\{\textsc{sat},\textsc{unsat},\textsc{unknown}\}$ and supporting evidence $\mathcal E$. A SAT result provides a satisfying assignment representing a feasible execution, a property counterexample, or an improving execution, depending on the verification mode. An UNSAT result establishes that the query has no satisfying assignment and may provide an unsatisfiable core identifying a subset of tracked constraints that, together with the untracked constraints, is sufficient for unsatisfiability. An UNKNOWN result leaves satisfiability undetermined. To ensure that feasible executions exist, a separate feasibility check is required. Optimality checking requires a feasible candidate $(\hat p,\hat\tau)$ with objective value $\hat J=J(\hat p,\hat\tau)$. An UNSAT result for the query with $J<\hat J$ establishes that $\hat J=J^*$.

\section{DQC-SMT Framework and SMT Encoding}\label{sec:methodology}
This section presents the DQC-SMT framework and develops the common SMT encoding for the optimization and formal verification problems defined in Section III.

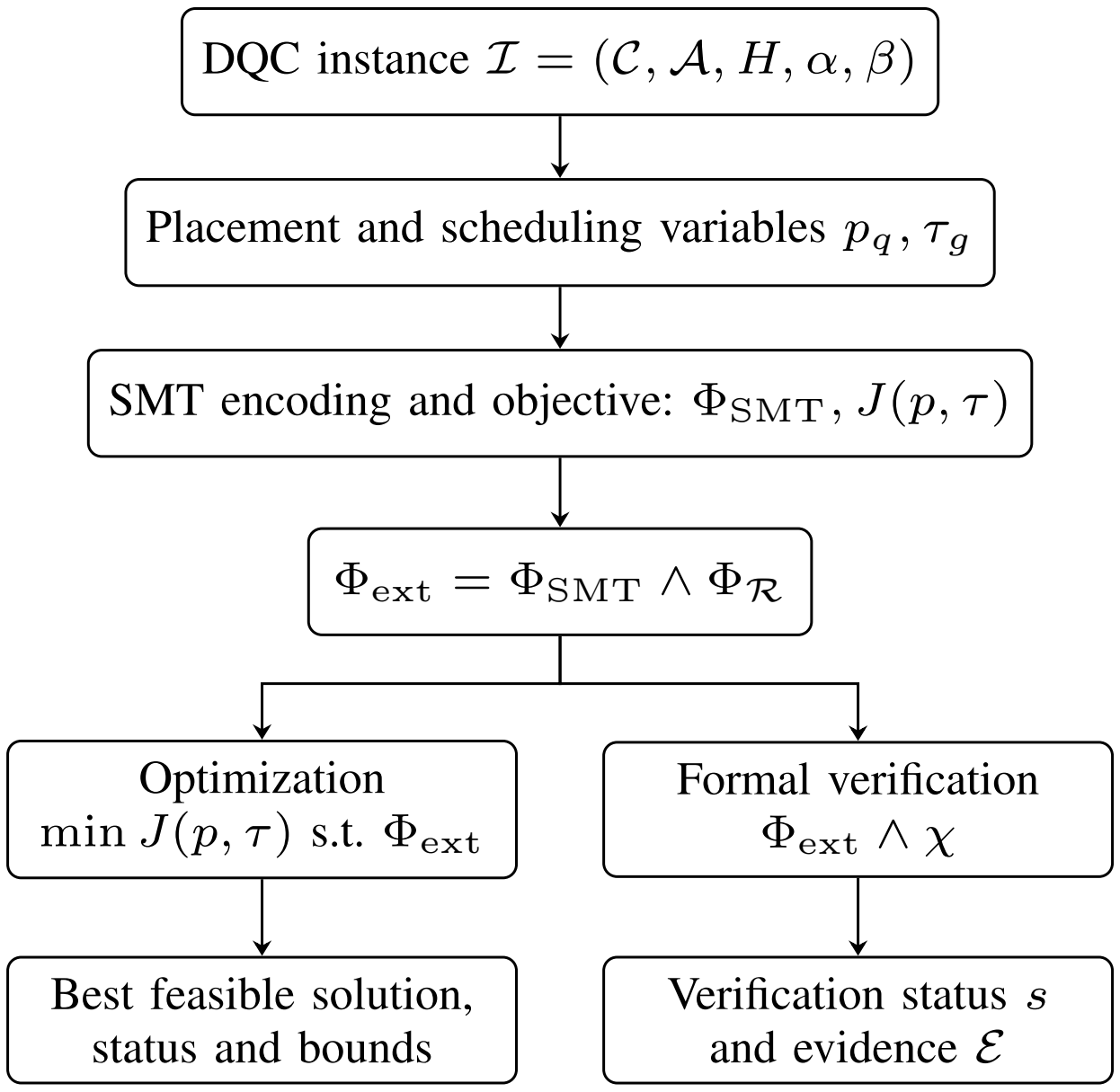
\begin{figure}[t]
\centering
\resizebox{0.92\columnwidth}{!}{%
\begin{tikzpicture}[font=\scriptsize,>=Stealth,
 block/.style={draw,rounded corners=2pt,align=center,minimum height=0.56cm,inner sep=3pt},
 arrow/.style={-{Stealth[length=2.3pt,width=2.8pt]},line width=0.4pt}]
 \node[block,minimum width=3.15cm] (input) at (0,0) {DQC instance $\mathcal I=(\mathcal C,\mathcal A,H,\alpha,\beta)$};
 \node[block,minimum width=3.15cm] (vars) at (0,-0.90) {Placement and scheduling variables $p_q,\tau_g$};
 \node[block,minimum width=3.15cm] (phi) at (0,-1.80) {SMT encoding and objective: $\Phi_{\mathrm{SMT}}, J(p,\tau)$};
 \node[block,minimum width=2.65cm] (ext) at (0,-2.74) {$\Phi_{\mathrm{ext}}=\Phi_{\mathrm{SMT}}\land\Phi_{\mathcal R}$};
 \node[block,minimum width=2.68cm] (opt) at (-1.57,-3.94) {Optimization\\$\min J(p,\tau)$ s.t. $\Phi_{\mathrm{ext}}$};
 \node[block,minimum width=2.68cm] (ver) at (1.57,-3.94) {Formal verification\\$\Phi_{\mathrm{ext}}\land\chi$};
 \node[block,minimum width=2.68cm] (om) at (-1.57,-5.05) {Best feasible solution,\\status and bounds};
 \node[block,minimum width=2.68cm] (vm) at (1.57,-5.05) {Verification status $s$\\and evidence $\mathcal E$};
 \draw[arrow] (input)--(vars);
 \draw[arrow] (vars)--(phi);
 \draw[arrow] (phi)--(ext);
 \draw[arrow] (ext.south) -- ++(0,-0.25) -| (opt.north);
 \draw[arrow] (ext.south) -- ++(0,-0.25) -| (ver.north);
 \draw[arrow] (opt)--(om);
 \draw[arrow] (ver)--(vm);
\end{tikzpicture}%
}
\setlength{\abovecaptionskip}{3pt}
\caption{Overview of DQC-SMT. The optimization and formal verification algorithms share the same SMT encoding.}
\label{fig:workflow}
\end{figure}

\subsection{Overview of DQC-SMT}
Figure~\ref{fig:workflow} illustrates the three components of DQC-SMT: SMT encoding, SMT-based optimization, and SMT-based formal verification. Given a DQC instance $\mathcal I$, we introduce placement and scheduling variables $p_q$ and $\tau_g$, from which we construct the SMT formula $\Phi_{\mathrm{SMT}}$ and objective function $J(p,\tau)$. Additional execution requirements in $\mathcal R$ are incorporated through $\Phi_{\mathcal R}$ to obtain the extended formula $\Phi_{\mathrm{ext}}$.

Algorithm~\ref{alg:main} addresses Problem~\ref{prob:optimization} by minimizing $J(p,\tau)$ subject to $\Phi_{\mathrm{ext}}$ and returns the best feasible solution (if found), status, and objective bounds. Algorithm~\ref{alg:verify} addresses Problem~\ref{prob:verification} by checking the satisfiability of $\Phi_{\mathrm{ext}}\land\chi$, where $\chi$ is defined in \eqref{eq:problemquery}, and returns a verification status $s$ and supporting evidence $\mathcal E$. Both algorithms share the same SMT encoding and are presented in Sections~\ref{sec:optimization} and~\ref{sec:verification}, respectively.

\subsection{Illustrative Example}\label{sec:example}
\begin{figure}[t]
\centering
\resizebox{0.92\columnwidth}{!}{%
\begin{tikzpicture}[font=\footnotesize,
  endpoint/.style={draw,rounded corners=2pt,align=center,minimum width=1.35cm,minimum height=0.85cm,inner sep=2pt},
  relay/.style={draw,circle,minimum size=0.48cm,inner sep=1pt}]
  \foreach \q/\y in {1/4.05,2/3.55,3/3.05,4/2.55}{
    \node at (0.35,\y) {$q_{\q}$};
    \draw (0.65,\y)--(6.45,\y);
  }
  \foreach \x/\ya/\yb in {2.35/4.05/3.55,2.35/3.05/2.55,4.75/3.55/3.05}{
    \draw (\x,\ya)--(\x,\yb);
    \fill (\x,\ya) circle (1.6pt);
    \draw (\x,\yb) circle (4pt);
    \draw (\x,\yb) ++(-4pt,0)--++(8pt,0);
    \draw (\x,\yb) ++(0,-4pt)--++(0,8pt);
  }
  \node[anchor=west] at (2.55,3.8) {$g_1$};
  \node[anchor=west] at (2.55,2.8) {$g_2$};
  \node[anchor=west] at (4.95,3.3) {$g_3$};
  \node at (3.45,2.12) {(a) Quantum circuit};
  \node[endpoint] (qa) at (0.78,0.65) {QPU $A$\\$\mathrm{Cap}_A=2$\\$E_A=1$};
  \node[relay] (r1) at (2.60,0.65) {$R_1$};
  \node[relay] (r2) at (4.30,0.65) {$R_2$};
  \node[endpoint] (qb) at (6.12,0.65) {QPU $B$\\$\mathrm{Cap}_B=2$\\$E_B=1$};
  \draw (qa.east)--(r1.west) (r1.east)--(r2.west) (r2.east)--(qb.west);
  \node at (3.45,1.45) {$C_{A,B}=C_{B,A}=3$};
  \node at (3.45,-0.12) {(b) Distributed quantum architecture};
\end{tikzpicture}
}
\setlength{\abovecaptionskip}{3pt}
\caption{Illustrative example: (a) quantum circuit with four logical qubits and three CNOT gates; (b) two QPUs connected through routing nodes $R_1$ and $R_2$. Only $A$ and $B$ host logical qubits. Intermediate-node resources are abstracted into the communication cost.}
\label{fig:example}
\end{figure}
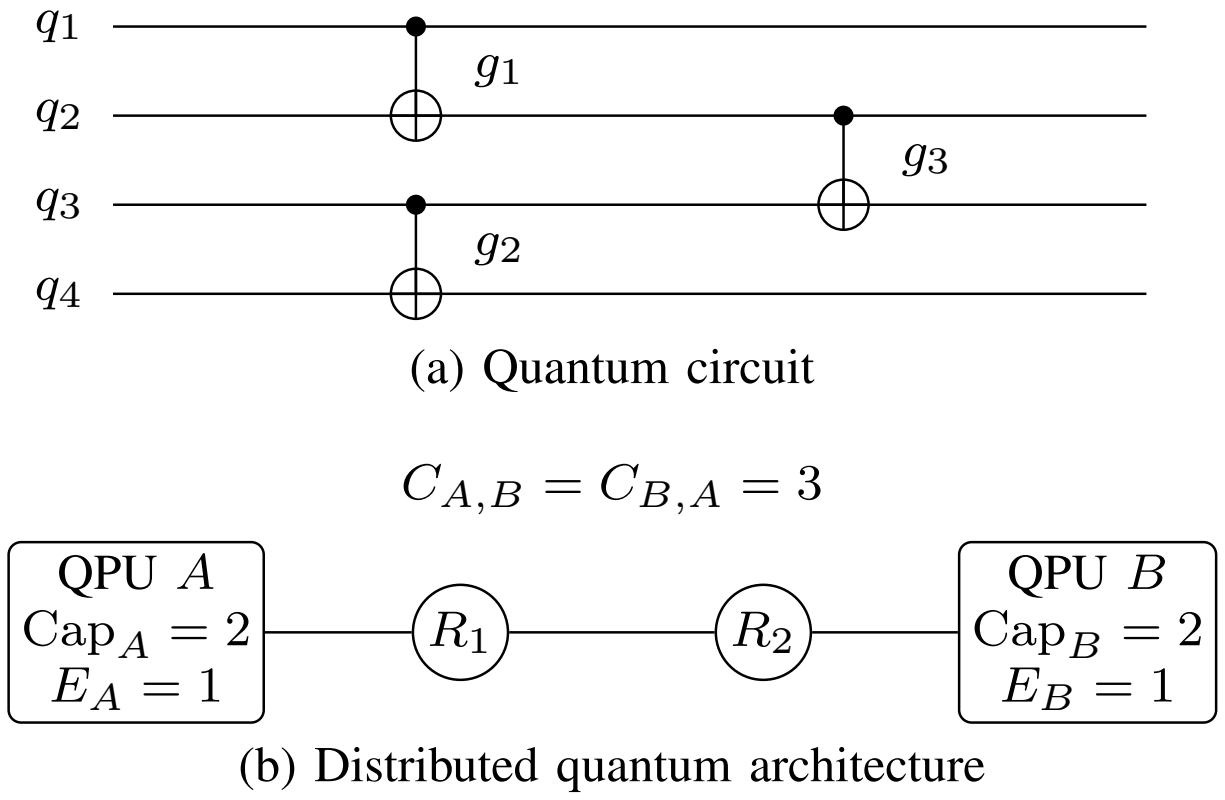

We use the example in Fig.~\ref{fig:example} throughout the development of the SMT encoding, optimization, and formal verification. The circuit in Fig.~\ref{fig:example}(a) contains four logical qubits $\Q=\{q_1,q_2,q_3,q_4\}$ and three CNOT gates $\G=\{g_1,g_2,g_3\}$, with control and target operands $(i_{g_1},j_{g_1})=(q_1,q_2)$, $(i_{g_2},j_{g_2})=(q_3,q_4)$, and $(i_{g_3},j_{g_3})=(q_2,q_3)$. Gates $g_1$ and $g_2$ are independent, while $g_3$ must follow both, giving the dependency relation $\Pcal=\{(g_1,g_3),(g_2,g_3)\}$.

The distributed architecture in Fig.~\ref{fig:example}(b) consists of two QPUs $\U=\{A,B\}$, each with computational capacity $\mathrm{Cap}_A=\mathrm{Cap}_B=2$ and communication capacity $E_A=E_B=1$. Local gates incur no communication cost, i.e., $C_{A,A}=C_{B,B}=0$, while $C_{A,B}=C_{B,A}=3$ reflects the three-hop route through $R_1$ and $R_2$. We consider an execution horizon $H=3$ and equal objective weights $\alpha=\beta=1$.

\subsection{SMT Encoding of Distributed Quantum Execution}\label{sec:encoding}
We construct an SMT encoding of distributed quantum circuit execution based on qubit placement and gate scheduling. Let $p_q$ denote the QPU assigned to logical qubit $q\in\Q$ and $\tau_g$ denote the execution slot of gate $g\in\G$. With each QPU assigned a distinct integer identifier, the domains of these variables are
\begin{align}
\label{eq:pdomain} &p_q\in\U, &&q\in\Q,\\
\label{eq:tdomain} &1\le\tau_g\le H, &&g\in\G.
\end{align}

A valid placement must respect the computational capacity of each QPU. Throughout the encoding, let $\Ind{B}$ denote the indicator of a Boolean expression $B$, equal to one when $B$ is true and zero otherwise. Counting the logical qubits assigned to each QPU gives the computational-capacity constraints
\begin{equation}\label{eq:compute}
\sum_{q\in\Q}\Ind{p_q=u}\le\mathrm{Cap}_u,
\qquad \forall u\in\U.
\end{equation}

While the computational-capacity constraints restrict qubit placement, gate scheduling must preserve the dependencies of the original circuit. Since each gate occupies one execution slot, every precedence edge requires
\begin{equation}\label{eq:precedence}
\tau_{g'}+1\le\tau_g,
\qquad\forall(g',g)\in\Pcal.
\end{equation}

Qubit placement also determines whether a gate is executed locally or requires inter-QPU communication. This distinction is captured by the remote-gate predicate
\begin{equation}\label{eq:remote}
d_g\ \triangleq\ (p_{i_g}\ne p_{j_g}),\qquad g\in\G.
\end{equation}
For the illustrative example in Fig.~\ref{fig:example}, \eqref{eq:pdomain} and \eqref{eq:tdomain} give four placement variables $p_{q_i}\in\{A,B\}$ and three scheduling variables $\tau_{g_i}\in\{1,2,3\}$. The computational-capacity constraints in \eqref{eq:compute} require $\sum_{i=1}^{4}\Ind{p_{q_i}=u}\le2$ for $u\in\{A,B\}$, while \eqref{eq:precedence} requires $\tau_{g_1}+1\le\tau_{g_3}$ and $\tau_{g_2}+1\le\tau_{g_3}$. Consider the placement $p_{q_1}=p_{q_3}=A$ and $p_{q_2}=p_{q_4}=B$, which satisfies computational capacity. Under this placement, \eqref{eq:remote} yields $d_{g_1}=d_{g_2}=d_{g_3}=\top$.

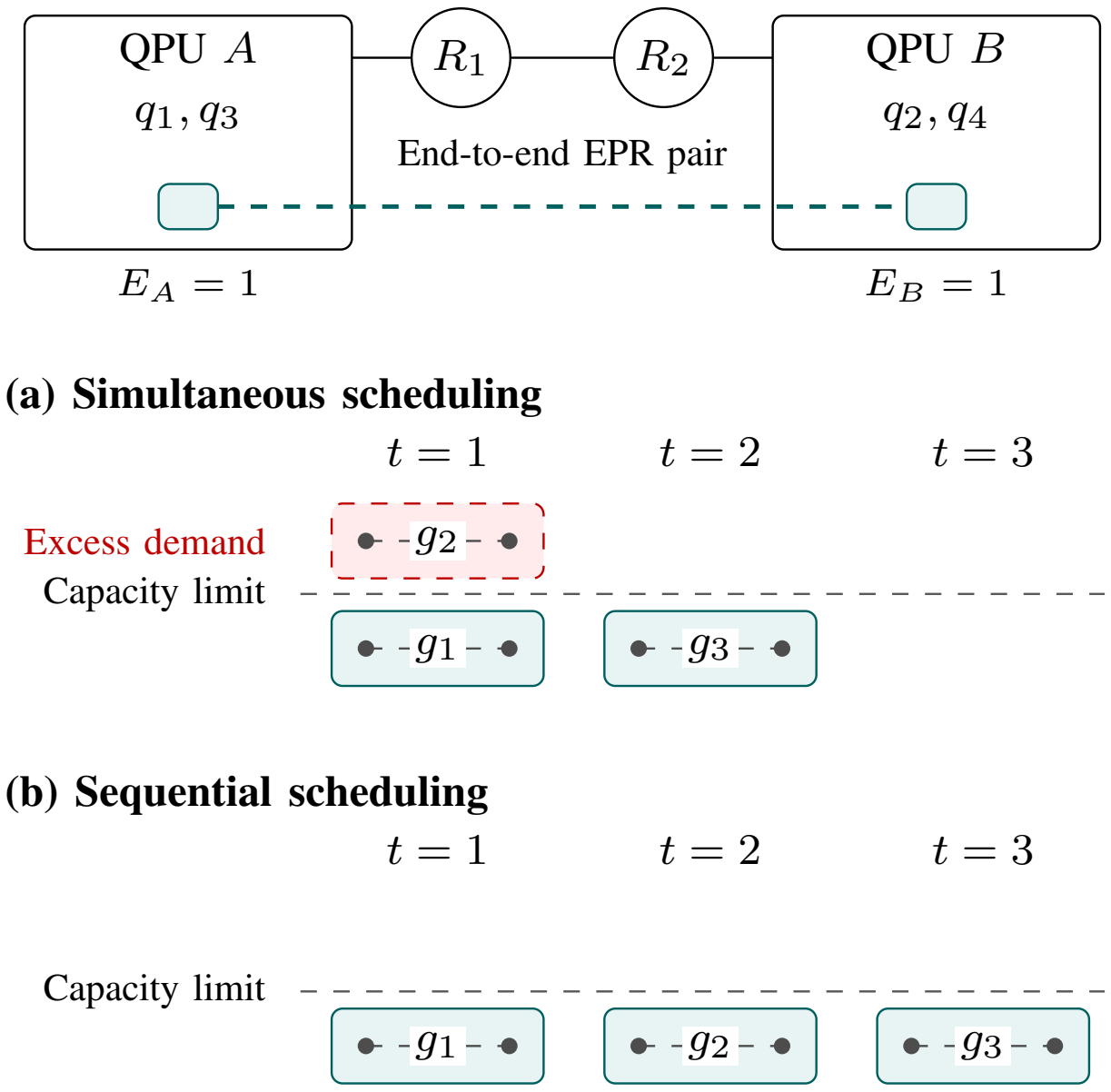
\begin{figure}[t]
\centering
\resizebox{0.92\columnwidth}{!}{%
\begin{tikzpicture}[font=\footnotesize,
 pair/.style={draw=teal!75!black,fill=teal!9,rounded corners=2pt},
 excess/.style={draw=red!75!black,fill=red!8,rounded corners=2pt,dashed}]
\foreach \x/\u/\qs in {1.3/A/{$q_1,q_3$},6.1/B/{$q_2,q_4$}}{
 \draw[rounded corners=2pt] (\x-1.05,5.55) rectangle (\x+1.05,7.05);
 \node at (\x,6.82) {QPU $\u$};
 \node at (\x,6.40) {\qs};
 \draw[pair] (\x-.19,5.68) rectangle (\x+.19,5.97);
}
\node[draw,circle,inner sep=2pt] (r1) at (3.05,6.78) {$R_1$};
\node[draw,circle,inner sep=2pt] (r2) at (4.35,6.78) {$R_2$};
\draw (2.35,6.78)--(r1.west) (r1.east)--(r2.west) (r2.east)--(5.05,6.78);
\draw[teal!75!black,dashed,thick] (1.49,5.825)--(5.91,5.825);
\node[above,font=\scriptsize] at (3.7,5.91) {End-to-end EPR pair};
\node[font=\scriptsize] at (1.3,5.32) {$E_A=1$};
\node[font=\scriptsize] at (6.1,5.32) {$E_B=1$};
\foreach \y/\heading in {2.55/{(a) Simultaneous scheduling},0/{(b) Sequential scheduling}}{
 \begin{scope}[shift={(0,\y)}]
 \node[anchor=west,font=\bfseries\footnotesize] at (0,2.05) {\heading};
 \foreach \x/\t in {2.9/1,4.65/2,6.4/3}{
  \node at (\x,1.7) {$t=\t$};

 }
 \draw[dashed,black!65] (2.02,.79)--(7.18,.79);
 \node[anchor=east,align=right,font=\scriptsize] at (1.92,.79) {Capacity limit};
 \end{scope}
}
\node[anchor=east,align=right,font=\scriptsize,text=red!75!black] at (1.92,3.68) {Excess demand};
\foreach \x/\y/\g/\sty in {2.9/2.99/1/pair,2.9/3.68/2/excess,4.65/2.99/3/pair,2.9/.44/1/pair,4.65/.44/2/pair,6.4/.44/3/pair}{
 \draw[\sty] (\x-.68,\y-.24) rectangle (\x+.68,\y+.24);
 \draw[black!70,dashed] (\x-.46,\y)--(\x+.46,\y);
 \fill[black!70] (\x-.46,\y) circle (1.5pt) (\x+.46,\y) circle (1.5pt);
 \node[fill=white,inner sep=1pt] at (\x,\y) {$g_\g$};
}
\end{tikzpicture}}
\setlength{\abovecaptionskip}{3pt}
\caption{JIT EPR demand and communication-qubit occupancy for the illustrative example in Fig.~\ref{fig:example} under the selected placement. Solid links show the physical route; the dashed teal line shows end-to-end entanglement. Each gate symbol represents one required EPR pair, and the dashed capacity limit represents $E_A=E_B=1$. (a) Simultaneous scheduling exceeds the communication capacity; the dashed red symbol represents excess demand, not a generated pair. (b) Sequential scheduling allows communication qubits to be reused across slots and satisfies the communication-capacity constraints. In (a), gates $g_1$ and $g_2$ require two pairs in slot 1, whereas in (b), each of the three slots requires exactly one pair. Both schedules respect gate precedence, but only (b) is feasible under the selected placement.}
\label{fig:allocation}
\end{figure}

The execution of remote gates introduces additional constraints on communication resources. Under the JIT entanglement generation model, each remote gate requires an EPR pair in its execution slot. Combining the remote-gate predicate with the scheduling variable gives the EPR-generation indicator
\begin{equation}\label{eq:jit}
y_{g,t}=\Ind{d_g\land(\tau_g=t)},
\quad g\in\G,\ t\in\T.
\end{equation}
Since each gate has exactly one execution slot, its total EPR demand satisfies
\begin{equation}\label{eq:eprcount}
\sum_{t\in\T}y_{g,t}=\Ind{d_g}.
\end{equation}
Thus, each remote gate requires exactly one EPR pair, whereas local gates require none. Each required EPR pair occupies one communication qubit at each endpoint QPU, and these qubits are released before the next slot. Combining the EPR-generation condition with the operand placements gives the communication-qubit occupancy of gate $g$ at QPU $u$ in slot $t$:
\begin{equation}\label{eq:occgate}
\begin{aligned}
r_{g,u,t}=\Ind{\substack{\tau_g=t\ \land\ d_g\ \land\\\ (p_{i_g}=u\ \lor\ p_{j_g}=u)}}.
\end{aligned}
\end{equation}
Summing these contributions over all gates gives the total occupancy at QPU $u$ in slot $t$:
\begin{equation}\label{eq:occ}
R_{u,t}=\sum_{g\in\G}r_{g,u,t}.
\end{equation}
The simultaneous execution of remote gates is therefore limited by each QPU's communication capacity:
\begin{equation}\label{eq:commcap}
R_{u,t}\le E_u,\quad\forall u\in\U,\ t\in\T.
\end{equation}
Under the illustrative placement in Fig.~\ref{fig:allocation}, all three CNOT gates require inter-QPU communication. Since each remote gate occupies one communication qubit at both QPUs, \eqref{eq:jit}--\eqref{eq:occ} give $R_{A,t}=R_{B,t}=\sum_{i=1}^{3}\Ind{\tau_{g_i}=t}$, and \eqref{eq:commcap} requires this occupancy to be at most one. In Fig.~\ref{fig:allocation}(a), scheduling $g_1$ and $g_2$ in slot 1 and $g_3$ in slot 2 satisfies precedence but violates communication capacity because $R_{A,1}=R_{B,1}=2$. The excess demand represents a required but unavailable EPR pair. In contrast, the sequential schedule in Fig.~\ref{fig:allocation}(b) satisfies both constraints, with $R_{A,t}=R_{B,t}=1$ for $t\in\{1,2,3\}$.

In addition to determining communication resource utilization, qubit placement determines the communication cost of each gate. The cost of gate $g$ is $c_g=C_{p_{i_g},p_{j_g}}$. Since operand placements are decision variables and architecture costs $C_{u,v}$ are fixed, we express this cost using indicator functions as
\begin{equation}\label{eq:costexpand}
\begin{aligned}
c_g=\sum_{u\in\U}\sum_{v\in\U}C_{u,v}\,
\Ind{p_{i_g}=u\land p_{j_g}=v}.
\end{aligned}
\end{equation}
Exactly one indicator evaluates to one, selecting the cost associated with the operand placements. Local gates incur no communication cost because $C_{u,u}=0$. For the running example, the selected placement yields $c_{g_1}=c_{g_2}=c_{g_3}=3$. 

The execution constraints developed above can now be combined into a single SMT formula. Let $\Phi_{\mathrm{dom}}$ denote the conjunction of the domain constraints in \eqref{eq:pdomain} and \eqref{eq:tdomain}, and let $\Phi_{\mathrm{comp}}$, $\Phi_{\mathrm{prec}}$, and $\Phi_{\mathrm{comm}}$ denote the conjunctions of the constraints in \eqref{eq:compute}, \eqref{eq:precedence}, and \eqref{eq:commcap}, respectively. The resulting formula is
\begin{equation}\label{eq:phi}
\Phi_{\mathrm{SMT}}=\Phi_{\mathrm{dom}}\land\Phi_{\mathrm{comp}}
\land\Phi_{\mathrm{prec}}\land\Phi_{\mathrm{comm}}.
\end{equation}
All remote-gate predicates, EPR-generation indicators, communication-qubit occupancy expressions, and communication costs are derived directly from the placement and scheduling variables. Consequently, the encoding requires only $|\Q|+|\G|$ independent integer decision variables.
\subsection{Objective Function and Additional Requirements}
Combining the objective function in \eqref{eq:objective} with the communication-cost expression in \eqref{eq:costexpand}, we obtain the objective function over the placement and scheduling variables:
\begin{equation}\label{eq:fullopt}
J(p,\tau)=\alpha\sum_{g\in\G}\tau_g+\beta\sum_{g\in\G}c_g.
\end{equation}
The feasible execution in Fig.~\ref{fig:allocation}(b) has schedule $\tau=(1,2,3)$ and communication costs $c_{g_1}=c_{g_2}=c_{g_3}=3$. With $\alpha=\beta=1$, its objective value is $J=6+9=15$.

Minimizing \eqref{eq:fullopt} subject to the SMT constraints in \eqref{eq:phi} optimizes distributed executions under the considered system model. Additional execution requirements can further restrict feasible executions through Boolean formulas over the placement and scheduling variables and their derived expressions, without introducing additional decision variables.

\noindent\emph{Gate execution deadlines:} Selected gates $g\in\G_D\subseteq\G$ must execute no later than their deadlines $D_g\in\T$:
\begin{equation}\label{eq:deadline}
\tau_g\le D_g,\qquad g\in\G_D.
\end{equation}
\emph{Dependency latency:} For selected edges $\Pcal_W\subseteq\Pcal$, integer bounds $W_{g',g}\ge1$ limit the interval between dependent gates:
\begin{equation}\label{eq:latency}
1\le\tau_g-\tau_{g'}\le W_{g',g},\quad(g',g)\in\Pcal_W.
\end{equation}
\emph{Conditional deadlines:} The remote-gate predicate in \eqref{eq:remote} allows deadlines $D_g\in\T$ for selected gates $\G_C\subseteq\G$ to apply only when they require inter-QPU communication:
\begin{equation}\label{eq:conditional}
d_g\Longrightarrow(\tau_g\le D_g),\quad g\in\G_C.
\end{equation}
\emph{Qubit co-location and separation:} In addition to timing requirements, applications may restrict the placement of distinct logical qubits $q_a,q_b\in\Q$:
\begin{equation}\label{eq:colocation}
\begin{cases}
p_{q_a}=p_{q_b}, & \text{co-location},\\
p_{q_a}\ne p_{q_b}, & \text{separation}.
\end{cases}
\end{equation}
Each selected requirement contributes a Boolean formula to $\mathcal R$. Their conjunction with $\Phi_{\mathrm{SMT}}$ yields $\Phi_{\mathrm{ext}}$ in \eqref{eq:extended}, which, together with \eqref{eq:fullopt}, provides the common representation for both problems in Section III. For the illustrative circuit, the deadline $\tau_{g_3}\le2$ excludes the execution in Fig.~\ref{fig:allocation}(b), whereas the co-location requirements $p_{q_1}=p_{q_2}$ and $p_{q_3}=p_{q_4}$ ensure that only $g_3$ is remote in every feasible execution.

\subsection{Encoding Size Analysis}\label{sec:encodingsize}
The SMT encoding contains $|\Q|+|\G|$ independent integer decision variables, corresponding to qubit placement and gate scheduling. This number grows linearly with the circuit size and is independent of the architecture and time horizon. The encoding contains $|\Q|+|\G|$ domain constraints, $|\U|$ computational-capacity constraints, $|\Pcal|$ precedence constraints, and $|\U|H$ communication-capacity constraints, yielding a total of $|\Q|+|\G|+|\U|+|\Pcal|+|\U|H$ constraints.

The computational-capacity constraints contain $O(|\U||\Q|)$ indicator terms, and the communication-capacity constraints contain $O(|\U|H|\G|)$ endpoint-indicator terms. The communication cost expression in \eqref{eq:costexpand} contains $O(|\G||\U|^2)$ conditional terms. These expressions contribute to the encoding size without introducing additional independent decision variables.

\subsection{Soundness and Completeness of the SMT Encoding}
We establish the correctness of the proposed SMT encoding under the considered system model. Definition~1 characterizes valid distributed executions, and Theorem~\ref{thm:correct} establishes the soundness and completeness of the SMT encoding with respect to these executions.
\begin{definition}[Valid JIT execution]
A placement and schedule $(p,\tau)$ is a valid JIT execution if every logical qubit is assigned to one QPU, every gate is assigned to one slot in $\T$, computational-capacity and precedence constraints hold, and each remote gate consumes one EPR pair in its execution slot without exceeding the communication-qubit capacity of either endpoint QPU.
\end{definition}
\begin{theorem}[Correctness of the DQC-SMT encoding]\label{thm:correct}
Under the system model of Section III, $(p,\tau)\models\Phi_{\mathrm{SMT}}$ if and only if $(p,\tau)$ is a valid JIT execution.
\end{theorem}
\begin{proof}
\emph{Soundness:} Suppose $(p,\tau)\models\Phi_{\mathrm{SMT}}$. Equations \eqref{eq:pdomain} and \eqref{eq:compute} ensure a capacity-feasible placement, while \eqref{eq:tdomain} and \eqref{eq:precedence} ensure a precedence-feasible schedule. For every remote gate identified by \eqref{eq:remote}, \eqref{eq:jit} and \eqref{eq:eprcount} establish that exactly one EPR pair is required in its execution slot. Equations \eqref{eq:occgate} and \eqref{eq:occ} determine the resulting endpoint occupancy, which is bounded by \eqref{eq:commcap}. Thus the execution is valid.\par
\emph{Completeness:} Assign $p_q$ and $\tau_g$ from any valid JIT execution. The domain, computational-capacity, and precedence constraints in \eqref{eq:pdomain}--\eqref{eq:precedence} hold by definition. Equations \eqref{eq:remote}--\eqref{eq:eprcount} represent its JIT EPR generation, and \eqref{eq:occgate} and \eqref{eq:occ} reproduce its endpoint occupancy. Since the execution respects communication capacity, \eqref{eq:commcap} holds. Hence all constraint families in \eqref{eq:phi} hold.
\end{proof}

Theorem~\ref{thm:correct} establishes the correspondence between satisfying assignments and valid JIT executions. Since \eqref{eq:costexpand} selects the cost associated with each gate's operand placements, the objective in \eqref{eq:fullopt} equals that in \eqref{eq:objective} for every valid JIT execution. Based on this formulation, we define the common encoding procedure for a DQC instance $\mathcal I$ as
\begin{equation}\label{eq:encode}
\operatorname{Encode}(\mathcal I)=(\Phi_{\mathrm{SMT}},J).
\end{equation}
We implement the encoding function $\operatorname{Encode}(\mathcal I)$ using Z3 in Python. The placement and scheduling variables are declared as integer variables (\texttt{Int}), with their domains and precedence relations expressed as integer constraints. Remote-gate predicates are represented directly by inequalities between placement variables. Computational and communication capacity constraints are implemented using pseudo-Boolean inequalities (\texttt{PbLe}), which limit the number of Boolean conditions in \eqref{eq:compute} and \eqref{eq:occgate} that can simultaneously hold without introducing explicit integer indicator variables. Communication costs are represented using conditional expressions based on the placement variables and fixed architecture costs. Additional execution requirements are constructed as Boolean formulas over the same symbolic variables and expressions. This implementation follows the encoding structure analyzed in Section IV-E and provides the common representation used by the optimization and verification algorithms.

\section{SMT-Based Optimization}\label{sec:optimization}
\subsection{Optimization Algorithm}
Given $\Phi_{\mathrm{ext}}$ and $J(p,\tau)$, we address Problem~\ref{prob:optimization} through incremental SMT-based optimization. Algorithm~\ref{alg:main} maintains lower and upper objective bounds and progressively tightens them through satisfiability checks.

\begin{algorithm}[!t]
\caption{SMT-Based DQC Optimization}\label{alg:main}
\begin{algorithmic}[1]
\Statex \textbf{Inputs:} DQC instance $\mathcal I$; requirements $\mathcal R$; optional solver time limit $T_{\max}$
\Statex \textbf{Outputs:} Status, best feasible solution $(p,\tau)$ if available, and objective bounds $L,U$
\State $(\Phi_{\mathrm{SMT}},J)\gets\operatorname{Encode}(\mathcal I)$ \Comment{SMT encoding \eqref{eq:encode}}
\State $\Phi_{\mathrm{ext}}\gets\Phi_{\mathrm{SMT}}\land\bigwedge_{\varphi\in\mathcal R}\varphi$
\State $S\gets\operatorname{Solver}(\Phi_{\mathrm{ext}})$ \Comment{Initialize search}
\State $(e_g)_{g\in\G}\gets\operatorname{EarliestSlots}(\mathcal I)$
\State $L\gets\alpha\sum_{g\in\G}e_g$; $U\gets+\infty$
\State $s\gets S.\operatorname{check}()$ \Comment{Check feasibility}
\If{$s\ne\textsc{sat}$}
  \State \Return $(s,\bot,L,U)$
\EndIf
\State $(p,\tau)\gets S.\operatorname{model}()$; $U\gets J(p,\tau)$
\While{$L<U\land t_{\mathrm{elapsed}}<T_{\max}$} \Comment{Binary search}
  \State $M\gets\lfloor(L+U)/2\rfloor$
  \State $s\gets S.\operatorname{check}(J\le M)$
  \If{$s=\textsc{sat}$}
    \State $(p,\tau)\gets S.\operatorname{model}()$; $U\gets J(p,\tau)$ \Comment{Update best}
  \ElsIf{$s=\textsc{unsat}$}
    \State $L\gets M+1$
  \Else
    \State \textbf{break}
  \EndIf
\EndWhile
\State \textbf{if} $L=U$ \textbf{then} \Return $(\textsc{optimal},(p,\tau),L,U)$
\State \Return $(\textsc{feasible},(p,\tau),L,U)$
\end{algorithmic}
\end{algorithm}

\noindent\textbf{1) SMT formula and objective bounds:} The operation $\operatorname{EarliestSlots}(\mathcal I)$ computes the earliest slot $e_g$ permitted by precedence for each gate, independently of other execution constraints. In topological order, $e_g=1$ for gates without predecessors and $e_g=1+\max_{(g',g)\in\Pcal}e_{g'}$ otherwise. Since $\tau_g\ge e_g$ and communication costs are nonnegative, $L=\alpha\sum_{g\in\G}e_g$ is a valid lower bound. An initial SAT check provides $U=J(p,\tau)$; UNSAT establishes infeasibility and UNKNOWN leaves feasibility undetermined. Each check uses the remaining time under $T_{\max}$ ($+\infty$ if omitted); $t_{\mathrm{elapsed}}$ denotes elapsed solver-search time.

\noindent\textbf{2) Incremental SMT-based optimization:} Given a feasible execution, $L\le J^*\le U$. At each iteration, the algorithm computes $M=\lfloor(L+U)/2\rfloor$. The operation $S.\operatorname{check}(J\le M)$ checks $\Phi_{\mathrm{ext}}$ with the temporary bound $J\le M$. For SAT, $S.\operatorname{model}()$ extracts $(p,\tau)$, yielding $U\le M$. For UNSAT, $J^*\ge M+1$ because the objective in Section III is integer-valued. Search terminates upon bound convergence, timeout, or UNKNOWN, returning the stored execution and bounds.

\subsection{Correctness of the Optimization Algorithm}
\begin{proposition}[Correctness of objective-bound search]
If Algorithm~\ref{alg:main} returns \textsc{optimal} or \textsc{feasible}, the returned execution satisfies $\Phi_{\mathrm{ext}}$ and attains $U$, with $L\le J^*\le U$. For \textsc{optimal}, $L=U=J^*$. If it returns \textsc{unsat}, no execution satisfies $\Phi_{\mathrm{ext}}$.
\end{proposition}
\vspace{-5pt}
\begin{proof}
The initial satisfiability check establishes feasibility or infeasibility by Theorem~\ref{thm:correct}. After a feasible model is obtained, the invariant $L\le J^*\le U$ holds, with $U$ attained by the stored feasible execution. A SAT bound query preserves the invariant by replacing $U$ with the attained objective. An UNSAT bound query establishes $J^*>M$, hence $J^*\ge M+1$ because the objective is integer-valued. Each conclusive iteration strictly decreases $U-L$; an inconclusive query leaves the bounds unchanged. Thus the returned feasible execution and bounds satisfy the invariant, with equality establishing optimality. The initial UNSAT result establishes infeasibility directly.
\end{proof}

For the illustrative circuit with $\mathcal R=\emptyset$, the earliest slots are $(1,1,2)$, giving $L=4$. Suppose the initial check returns the feasible execution in Fig.~\ref{fig:allocation} with $p=(A,B,A,B)$ and $\tau=(1,2,3)$, giving $U=15$. A possible search first checks $J\le9$ and obtains $p=(A,A,B,B)$ and $\tau=(1,1,2)$, with $J=7$, updating $U$ to 7. The subsequent queries $J\le5$ and $J\le6$ are UNSAT, raising $L$ to 6 and then 7. Indeed, precedence requires $\sum_g\tau_g\ge4$, and at least one gate must be remote to satisfy computational capacity, giving $J\ge7$. The bounds converge at $J^*=7$, consistent with the Z3 result.

Algorithm~\ref{alg:main} is implemented using the Z3 \texttt{Solver} interface. The solver maintains $\Phi_{\mathrm{ext}}$ throughout the search; each intermediate objective bound is temporarily asserted using \texttt{push()} and removed using \texttt{pop()} after checking satisfiability and extracting any satisfying model. The optimization implementation tightens gate-slot domains using precedence, omits communication capacity constraints when a conservative concurrency bound cannot exceed capacity, and uses Boolean cost expressions. These reductions preserve the execution constraints and objective.

\section{SMT-Based Formal Verification}\label{sec:verification}
\subsection{SMT-Based Verification Queries}
We address Problem~\ref{prob:verification} by formulating feasibility checking, property verification, and optimality checking as satisfiability problems based on the extended SMT formula $\Phi_{\mathrm{ext}}$ in \eqref{eq:extended}.

\emph{Feasibility checking:} To determine whether the additional requirements can be satisfied under the considered system model, we check $\Phi_{\mathrm{ext}}$. SAT provides a feasible execution satisfying the base constraints and additional requirements, whereas UNSAT establishes that no such execution exists.

\emph{Property verification:} Given a property $\psi$ over the execution variables, we determine whether every feasible execution satisfying $\mathcal R$ also satisfies $\psi$ by checking $\Phi_{\mathrm{ext}}\land\neg\psi$. SAT provides a counterexample, demonstrating that the requirements are insufficient to guarantee the property. UNSAT establishes the universal property. To ensure that feasible executions exist, satisfiability of $\Phi_{\mathrm{ext}}$ must be established separately.

\emph{Optimality checking:} Given a feasible candidate $(\hat p,\hat\tau)$ satisfying $\Phi_{\mathrm{ext}}$ with $\hat J=J(\hat p,\hat\tau)$, we check whether another feasible execution achieves a strictly smaller objective:
\begin{equation}\label{eq:bound}
\Phi_{\mathrm{ext}}\land(J(p,\tau)<\hat J).
\end{equation}
SAT provides an execution with a smaller objective value, whereas UNSAT establishes that the candidate is optimal.

\subsection{Formal Verification Algorithm}

\begin{algorithm}[!t]
\caption{SMT-Based DQC Verification}\label{alg:verify}
\begin{algorithmic}[1]
\Statex \textbf{Inputs:} DQC instance $\mathcal I$; requirements $\mathcal R$; mode $m$; property $\psi$ or feasible candidate value $\hat J$, as applicable
\Statex \textbf{Outputs:} Verification status $s$ and supporting evidence $\mathcal E$
\State $(\Phi_{\mathrm{SMT}},J)\gets\operatorname{Encode}(\mathcal I)$ \Comment{SMT encoding \eqref{eq:encode}}
\State $S\gets\operatorname{Solver}(\Phi_{\mathrm{SMT}})$ \Comment{Initialize solver}
\State $\Lambda\gets\{\ell_\varphi\mid\varphi\in\mathcal R\}$ \Comment{Fresh labels}
\For{$\varphi\in\mathcal R$} \Comment{Track requirements}
  \State $S.\operatorname{assert\_and\_track}(\varphi,\ell_{\varphi})$
\EndFor
\State $\chi\gets\top$ \Comment{Select verification query}
\If{$m=\textsc{property}$}
  \State $\chi\gets\neg\psi$
\ElsIf{$m=\textsc{optimality}$}
  \State $\chi\gets(J<\hat J)$
\EndIf
\State $S.\operatorname{add}(\chi)$
\State $s\gets S.\operatorname{check}()$ \Comment{Check satisfiability}
\State $\mathcal E\gets\bot$
\If{$s=\textsc{sat}$} \Comment{Extract supporting evidence}
  \State $(p,\tau)\gets S.\operatorname{model}();\quad\mathcal E\gets(p,\tau)$
\ElsIf{$s=\textsc{unsat}$}
  \State $\mathcal E\gets S.\operatorname{unsat\_core}()$
\EndIf
\State \Return $(s,\mathcal E)$
\end{algorithmic}
\end{algorithm}

Algorithm~\ref{alg:verify} obtains the base constraints and objective from $\operatorname{Encode}(\mathcal I)$ and initializes $S$ with $\Phi_{\mathrm{SMT}}$. To identify requirements contributing to unsatisfiability, it introduces fresh Boolean tracking labels $\Lambda=\{\ell_\varphi\mid\varphi\in\mathcal R\}$, one distinct label per requirement, none occurring in the original query. Unlike ordinary assertion, $S.\operatorname{assert\_and\_track}(\varphi,\ell_\varphi)$ associates the asserted requirement with its label for subsequent core extraction. Since all tracked requirements are enforced during checking and the labels are fresh, tracking preserves the feasible executions.

The algorithm initializes $\chi$ to $\top$ for feasibility checking and replaces it with $\neg\psi$ or $(J<\hat J)$ for property or optimality checking, respectively. Asserting $\chi$ without a tracking label keeps the verification condition fixed while identifying sufficient subsets of $\mathcal R$. Thus $S.\operatorname{check}()$ checks $\Phi_{\mathrm{ext}}\land\chi$, subject to the interpretation of each mode in Section VI-A.

For SAT, the placement and scheduling assignments extracted from the model provide a feasible witness, counterexample, or improving execution, respectively. For UNSAT, the returned labels identify requirements sufficient for unsatisfiability together with $\Phi_{\mathrm{SMT}}$ and $\chi$. The core need not be minimal; an empty core indicates that the untracked assertions alone are inconsistent. For UNKNOWN, no conclusive evidence is returned ($\mathcal E=\bot$).

\subsection{Correctness of the Verification Algorithm}
By Theorem~\ref{thm:correct}, models of $\Phi_{\mathrm{ext}}$ correspond exactly to valid executions satisfying $\mathcal R$. Algorithm~\ref{alg:verify} therefore returns a feasible witness for SAT in feasibility mode and establishes infeasibility for UNSAT. Tracking labels do not restrict the execution variables beyond the asserted requirements. The following Propositions 2 and 3 establish the correctness of property verification and optimality checking, respectively. Proposition 4 establishes the validity of the UNSAT cores returned by Algorithm~\ref{alg:verify}.

\vspace{-5pt}
\begin{proposition}[Property verification]\label{prop:property}
For any property $\psi$ over the execution variables, every execution satisfying $\Phi_{\mathrm{ext}}$ satisfies $\psi$ if and only if $\Phi_{\mathrm{ext}}\land\neg\psi$ is unsatisfiable.
\end{proposition}
\vspace{-5pt}
\noindent\textit{Proof:}
By Theorem~\ref{thm:correct}, a model of the conjunction corresponds exactly to a feasible execution satisfying $\mathcal R$ and violating $\psi$. Thus the universal property holds if and only if the conjunction is unsatisfiable.
\par

\vspace{-6pt}
\begin{proposition}[Optimality checking]\label{thm:opt}
Let $(\hat p,\hat\tau)$ satisfy $\Phi_{\mathrm{ext}}$ and attain $\hat J$. It minimizes $J$ among executions satisfying $\mathcal R$ if and only if \eqref{eq:bound} is \textsc{unsat}.
\end{proposition}
\vspace{-5pt}
\noindent\textit{Proof:}
By Theorem~\ref{thm:correct}, \eqref{eq:bound} is satisfiable if and only if a feasible execution satisfying $\mathcal R$ exists with $J<\hat J$. Hence, \eqref{eq:bound} is unsatisfiable if and only if $J\geq\hat J$ for every such execution. Since the feasible candidate attains $\hat J$, this condition is equivalent to its optimality.
\par

\begin{proposition}[Validity of UNSAT cores]\label{prop:core}
If Algorithm~\ref{alg:verify} returns UNSAT with core $\mathcal E$, then $\Phi_{\mathrm{SMT}}\land\bigwedge_{\ell_\varphi\in\mathcal E}\varphi\land\chi$ is unsatisfiable.
\end{proposition}
\vspace{-5pt}
\noindent\textit{Proof:}
Algorithm~\ref{alg:verify} associates each requirement $\varphi\in\mathcal R$ with a distinct fresh Boolean label $\ell_\varphi$, while asserting $\Phi_{\mathrm{SMT}}$ and $\chi$ without tracking labels. By the semantics of UNSAT core extraction, activating only the labels in $\mathcal E$ suffices for unsatisfiability. Since all labels are fresh, the remaining labels can be set to false without restricting the execution variables. Hence $\Phi_{\mathrm{SMT}}\land\bigwedge_{\ell_\varphi\in\mathcal E}\varphi\land\chi$ is unsatisfiable.
\par

For the illustrative circuit, the feasibility query with $\mathcal R=\emptyset$ is SAT, with witness $p=(A,A,B,B)$ and $\tau=(1,1,2)$. For this candidate with $\hat J=7$, the optimality query $\Phi_{\mathrm{SMT}}\land(J<7)$ is UNSAT, establishing optimality. Adding the deadline $\tau_{g_3}\le1$ yields UNSAT, with its tracking label necessarily in the UNSAT core. For property verification, let $\psi\equiv(\tau_{g_3}\ge2)$. The query $\Phi_{\mathrm{SMT}}\land\neg\psi$ is UNSAT, establishing that the property holds for all feasible executions. Under the placement in Fig.~\ref{fig:allocation}, fixing the schedule to $(1,1,2)$ gives UNSAT, whereas fixing it to $(1,2,3)$ gives SAT, demonstrating the effect of communication capacity independently of precedence. For communication cost verification, let $\psi\equiv(\sum_{g\in\G}c_g\le3)$. The placement $(A,B,A,B)$ with schedule $(1,2,3)$ is a feasible counterexample with communication cost 9. Adding the requirements $p_{q_1}=p_{q_2}$ and $p_{q_3}=p_{q_4}$ forces the two pairs onto different QPUs, so only $g_3$ is remote and the cost is 3. The extended feasibility query is SAT, while $\Phi_{\mathrm{ext}}\land\neg\psi$ is UNSAT.

Algorithm~\ref{alg:verify} is implemented using Z3 with the complete SMT encoding presented in Section IV. Unlike the optimization procedure, the verification procedure does not introduce symmetry-breaking constraints, since they may exclude feasible executions relevant to property verification. Each SAT witness is checked against the base execution constraints, additional requirements, and verification condition. For each UNSAT result, a separate satisfiability check uses the requirements associated with the returned core together with the untracked assertions to confirm their sufficiency for unsatisfiability.

\section{Experimental Evaluation and Results}\label{sec:experiments}
We evaluate DQC-SMT in terms of computational performance, scalability, and formal verification capabilities. The optimization experiments compare DQC-SMT with UNIQ \cite{uniq}, while the verification experiments examine execution feasibility, property verification, optimality checking, and conflicting requirements. All experiments were conducted on a system equipped with an Intel Core i7-7700HQ processor (2.80 GHz, 4 cores, 8 threads) and 32 GB of RAM, using Python 3.12.5, Z3 5.4.1, OR-Tools 9.15.6755, and IBM Qiskit 2.3.0 \cite{qiskit2024}.

\subsection{Optimization}

\subsubsection{Experimental Setup}
We compare DQC-SMT with UNIQ, an existing nonlinear integer programming approach for distributed quantum circuit optimization. UNIQ is implemented using an exact CP-SAT linearization with explicit EPR-generation decisions. Both approaches minimize the objective function in (4) under identical circuit and resource configurations.

The benchmark suite consists of 7 configurations with 5 independently generated instances per configuration, yielding 35 instances evaluated by both approaches. Circuits contain CNOT gates with precedence constraints. QPUs are connected in a closed loop, and $C_{u,v}$ is the number of links on the shortest path between QPUs $u$ and $v$. Computational capacity is balanced across QPUs, with $E_u=\lceil\mathrm{Cap}_u/2\rceil$. The circuit execution time horizon is set to $H=|\G|$, allowing sufficient time slots for sequential gate execution. The objective weights are $\alpha=\beta=1$. The coherence limit in UNIQ is 3 slots, whereas DQC-SMT follows the JIT model.\footnote{The source code, benchmark instances, and experimental results are available upon reasonable request.}

\begin{table}[!t]
\caption{Performance comparison of UNIQ and DQC-SMT}
\label{tab:benchmarks}\centering\footnotesize
\setlength{\tabcolsep}{3pt}
\begin{tabular*}{\columnwidth}{@{\extracolsep{\fill}}c c c c c c@{}}\toprule
Config. & \multicolumn{3}{c}{Runtime (s)} & \multicolumn{2}{c}{Peak memory (MB)}\\
\cmidrule(lr){2-4}\cmidrule(lr){5-6}
$(Q,G,D,U)$ & UNIQ & SMT & Speedup & UNIQ & SMT\\\midrule
(5,8,6,2) & 0.118 & \textbf{0.057} & 2.07$\times$ & 83.50 & \textbf{50.10} \\
(8,10,6,2) & 0.209 & \textbf{0.112} & 1.87$\times$ & 84.31 & \textbf{50.79} \\
(9,10,7,3) & 0.423 & \textbf{0.149} & 2.84$\times$ & 86.13 & \textbf{51.08} \\
(10,15,10,2) & 0.557 & \textbf{0.201} & 2.77$\times$ & 87.05 & \textbf{51.25} \\
(12,12,6,3) & 1.213 & \textbf{0.284} & 4.27$\times$ & 88.87 & \textbf{51.99} \\
(12,12,6,4) & 2.768 & \textbf{0.475} & 5.83$\times$ & 93.77 & \textbf{52.47} \\
(12,18,9,3) & 3.805 & \textbf{0.708} & 5.37$\times$ & 97.08 & \textbf{53.93} \\
\bottomrule
\end{tabular*}
\par\smallskip
\begin{minipage}{\columnwidth}\footnotesize
$Q$: qubits; $G$: CNOTs; $D$: depth; $U$: QPUs. SMT denotes DQC-SMT.
\end{minipage}
\end{table}

\begin{figure*}[!t]
\centering
\includegraphics[width=0.90\textwidth]{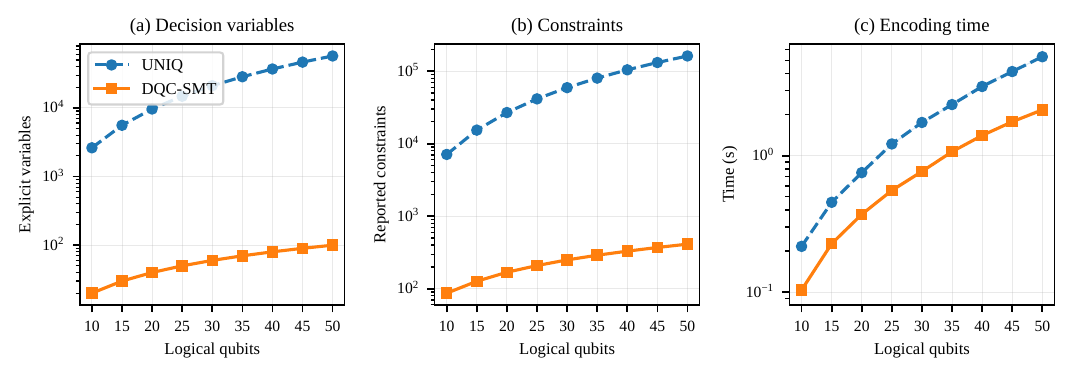}
\setlength{\abovecaptionskip}{3pt}
\caption{Encoding growth: (a) decision variables, (b) reported constraints, and (c) encoding time. Each configuration has five instances, with equal numbers of logical qubits and CNOT gates, five QPUs, and horizon $H=n$. Lines show medians across instances; reported counts refer to the constructed encodings rather than internal solver representations.}
\label{fig:encodinggrowth}
\vspace{-5pt}
\end{figure*}
\begin{figure*}[!t]
\centering
\includegraphics[width=0.90\textwidth]{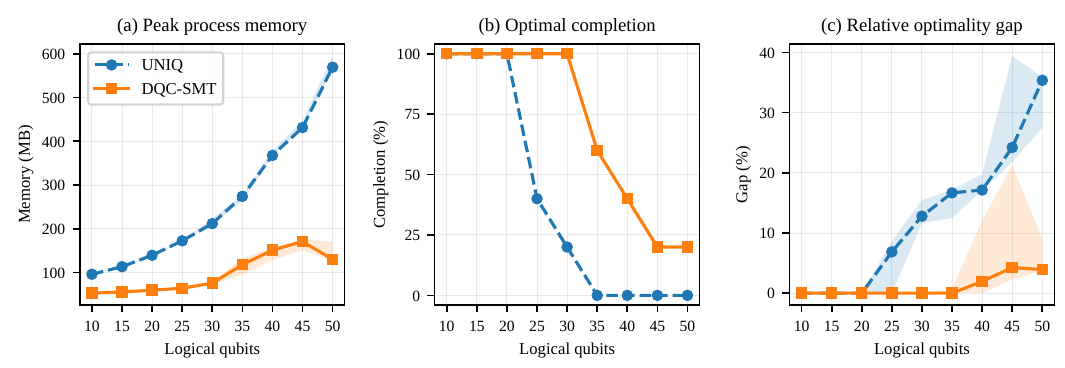}
\setlength{\abovecaptionskip}{3pt}
\caption{Optimization scalability (45 instances, 300~s limit): (a) peak memory consumption, (b) percentage solved to optimality, and (c) relative optimality gap. Lines in (a) and (c) show medians; shaded regions indicate interquartile ranges (25th--75th percentiles). Each circuit size has five instances. Optimal completion requires a proof of optimality, not merely a feasible execution. The relative gap is $100(U-L)/U$, where $U$ is the feasible objective and $L$ is its lower bound.}
\label{fig:scalability}
\vspace{-5pt}
\end{figure*}

Solver configurations were selected using independent preliminary instances, prioritizing successful completion followed by the geometric mean of normalized runtimes. For the scalability study, we consider circuits with 10 to 50 logical qubits in increments of 5, with the number of CNOT gates equal to the number of qubits. 5 instances are generated for each configuration, yielding 45 instances evaluated by both approaches. The distributed architecture consists of 5 QPUs connected in a closed loop, with each QPU connected to its two neighbors. All other settings remain unchanged. The solver time limit is $T_{\max}=300$~s for each optimization run.

A run is classified as feasible if it returns a validated feasible execution and optimal if it establishes the optimality of the returned execution. For runs without established optimality, we record the best feasible objective and bounds and use 300~s in the scalability runtime statistics. Speedup is calculated for each instance as the runtime of UNIQ divided by that of DQC-SMT.

\subsubsection{Computational Performance}
An initial validation suite comprises 4 instances and 6 solver variants. All returned validated optimal solutions with matching objectives within each instance. Both approaches also obtained validated optimal solutions with identical objective values for all 35 comparative instances.

Table~\ref{tab:benchmarks} reports median runtime (encoding and solving) and peak memory consumption across 5 instances per configuration. The speedups in the table are ratios of median runtimes. DQC-SMT achieves lower median runtime in all 7 configurations and is faster on 33 of the 35 instances. Across the instances, the median and geometric mean speedups are $3.70\times$ and $3.34\times$, respectively, with a maximum of $8.66\times$. DQC-SMT achieves lower overall peak memory consumption across all 35 instances, with a median reduction of 41.32\%. These results demonstrate that DQC-SMT improves computational efficiency while preserving solution optimality in the evaluated instances.

\subsubsection{Scalability Analysis}
Following Section~IV-E, we examine how encoding size and encoding time grow with circuit size. Across the 35 comparative instances, the median reductions in reported variable and constraint counts are 98.02\% and 97.89\%, respectively. Each scalability instance contains $n$ logical qubits and $n$ CNOT gates, with 5 QPUs and $H=n$. The base encoding therefore contains $2n$ independent decision variables and $7n+5+|\Pcal|$ constraints. The communication-capacity expressions contain $O(n^2)$ indicator terms, while the communication cost expression contains $O(n)$ conditional terms. The reported constraint counts agree with this analysis across all 45 instances after accounting for redundant communication-capacity constraints removed during construction and one rotational symmetry-breaking constraint added for optimization. At 50 qubits, the median precedence count is 56 and no communication-capacity constraints are removed, yielding 412 constraints. Figure~\ref{fig:encodinggrowth} shows 100 decision variables and 412 reported constraints for DQC-SMT at 50 qubits, compared with 57,060 and 161,741 for UNIQ. Median encoding time is 2.17~s versus 5.33~s.

\begin{table*}[!t]
\caption{Formal verification results for 53 benchmark instances}
\label{tab:verification}\centering\footnotesize
\begin{tabular*}{\textwidth}{@{\extracolsep{\fill}}lllrrrr@{}}\toprule
Verification scenario & Mode $m$ & SMT query & Queries & SAT & UNSAT & Median time (ms)\\\midrule
Candidate execution feasibility & Feasibility & $\Phi_{\mathrm{SMT}}\land\varphi_{\mathrm{fix}}$ & 53 & 53 & 0 & 17.34\\
\midrule
Gate deadline &  & $\Phi_{\mathrm{SMT}}\land(\tau_b\le D_b)$ & 106 & 58 & 48 & 16.53\\
Dependency latency &  & $\Phi_{\mathrm{SMT}}\land(1\le\tau_b-\tau_a\le W_{a,b})$ & 106 & 91 & 15 & 18.55\\
Conditional deadline &  & $\Phi_{\mathrm{SMT}}\land(d_g\Rightarrow\tau_g\le D_g)$ & 105 & 105 & 0 & 20.35\\
Qubit co-location &  & $\Phi_{\mathrm{SMT}}\land(p_i=p_j)$ & 53 & 53 & 0 & 18.27\\
Qubit separation &  & $\Phi_{\mathrm{SMT}}\land(p_i\ne p_j)$ & 53 & 53 & 0 & 20.68\\
\midrule
Combined requirements &  & $\Phi_{\mathrm{ext}}$ & 2,700 & 1,715 & 985 & 17.40\\
Conflicting placement requirements &  & $\Phi_{\mathrm{SMT}}\land(p_i=p_j)\land(p_i\ne p_j)$ & 53 & 0 & 53 & 14.32\\
\midrule
Property satisfaction & Property & $\Phi_{\mathrm{ext}}\land\neg\psi$ & 53 & 0 & 53 & 14.82\\
Counterexample generation &  & $\Phi_{\mathrm{ext}}\land\neg\psi'$ & 53 & 53 & 0 & 17.93\\
\midrule
Global optimality & Optimality & $\Phi_{\mathrm{SMT}}\land(J<\hat J)$ & 48 & 0 & 48 & 79.57\\
Constrained optimality &  & $\Phi_{\mathrm{ext}}\land(J<\hat J_{\mathcal R})$ & 48 & 0 & 48 & 45.57\\
Suboptimality detection &  & $\Phi_{\mathrm{SMT}}\land(J<\hat J)$ & 48 & 48 & 0 & 37.30\\
\midrule
\textbf{Total} & & & \textbf{3,479} & \textbf{2,229} & \textbf{1,250} & \textbf{17.94}\\\bottomrule
\end{tabular*}
\end{table*}

Both methods return validated feasible executions for all 45 instances. Figure~\ref{fig:scalability}(a) shows lower median peak memory consumption for DQC-SMT across all configurations, with 129.67~MB versus 569.72~MB at 50 qubits. The median reduction across all instances is 59.41\%. Figure~\ref{fig:scalability}(b) shows that DQC-SMT establishes optimality for all instances through 30 qubits, compared with 20 qubits for UNIQ. Overall, optimality is established for 32/45 and 18/45 instances, respectively, with identical objective values on the 18 instances solved to optimality by both approaches. The median speedup on these 18 instances is $14.19\times$. Across all 45 instances, median runtime is 33.66~s for DQC-SMT and 300~s for UNIQ.

As circuit size increases, establishing optimality within the time limit becomes more challenging, making solution quality an important measure of optimization performance. Given a feasible objective value $U>0$ and a lower bound $L$, the relative optimality gap is $100(U-L)/U$, indicating the maximum possible improvement relative to $U$. Figure~\ref{fig:scalability}(c) shows a median reduction of 9.20 percentage points across all 45 instances. At 50 qubits, DQC-SMT reduces the median gap from 35.37\% to 3.92\% (an 88.92\% reduction) and achieves a median reduction of 29.49\% in feasible objective values. These results demonstrate that DQC-SMT establishes optimality for more instances and obtains better feasible executions with smaller relative optimality gaps at larger circuit sizes.

\subsection{Formal Verification}

\subsubsection{Experimental Setup}
We evaluate Algorithm~\ref{alg:verify} on the 35 instances in Table~\ref{tab:benchmarks} and 18 additional instances, yielding 53 instances across 16 configurations. The additional configurations, given as (qubits, CNOTs, QPUs), are $(12,15,4)$, $(15,15,5)$, $(16,16,4)$, $(16,20,4)$, $(20,20,4)$, $(20,25,4)$, $(20,30,5)$, $(25,25,5)$, and $(25,30,5)$, with 2 instances per configuration. For each instance, we use a feasible execution to construct verification requirements. Of these 53 executions, 48 are optimal. We evaluate the verification outcomes (SAT, UNSAT, or UNKNOWN) and solver-check times. Table~\ref{tab:verification} summarizes the verification queries and their outcomes. Verification time is measured as the duration of the primary \texttt{Solver.check()} call in Z3, excluding encoding, solver setup, and evidence validation.

\begin{figure*}[!t]
\centering
\includegraphics[width=0.86\textwidth,trim=0 3pt 0 20pt,clip]{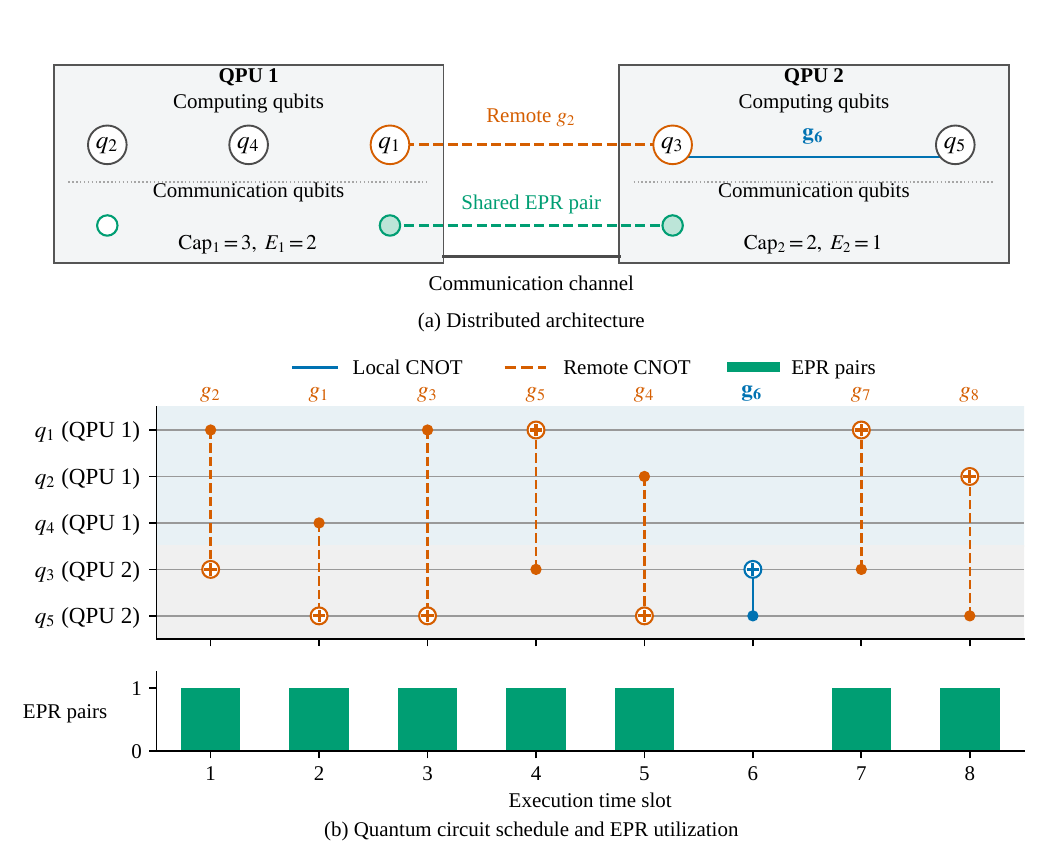}
\setlength{\abovecaptionskip}{3pt}
\caption{Communication cost counterexample: (a) qubit placement and EPR generation in slot 1; (b) gate scheduling and JIT EPR utilization. The two QPUs have computational capacities $(3,2)$ and communication capacities $(2,1)$. Seven remote gates and one local gate execute within eight slots without exceeding endpoint capacities. The resulting communication cost of 7 violates the bound of 6, demonstrating that feasibility alone does not guarantee the specified cost property.}
\label{fig:commverification}
\vspace{-4pt}
\end{figure*}

\subsubsection{Verification of Execution Requirements, Properties, and Optimality}
We first evaluate candidate execution feasibility. For a candidate placement $\hat p$ and schedule $\hat\tau$, we fix the decision variables using $\varphi_{\mathrm{fix}}\equiv (\bigwedge_{q\in\Q}p_q=\hat p_q)\land(\bigwedge_{g\in\G}\tau_g=\hat\tau_g)$. All 53 queries return SAT, confirming that the candidates satisfy the execution constraints independently of how they are generated.

To investigate the feasibility of individual and combined requirements, for each instance we construct five requirements satisfied by the feasible execution. For a precedence pair $(a,b)$, the deadline and latency bounds in \eqref{eq:deadline} and \eqref{eq:latency} are $D_b=\hat\tau_b$ and $W_{a,b}=\hat\tau_b-\hat\tau_a$. The conditional deadline in \eqref{eq:conditional} uses $D_g=\hat\tau_g$ for a remote gate $g$. Co-location and separation use pairs assigned to the same and different QPUs, respectively. To evaluate feasibility under more restrictive requirements, we construct a second set with tighter deadline and dependency latency bounds. We check individual requirements and their combinations using \eqref{eq:extended}, omitting unchanged queries.

Table~\ref{tab:verification} shows 48 UNSAT gate deadline queries and 15 UNSAT dependency latency queries. All conditional deadline and individual placement queries return SAT; a conditional deadline can also be satisfied by executing the selected gate locally. Among the 2,700 combined queries, 1,715 return SAT and 985 return UNSAT. Thus, DQC-SMT can determine whether timing and placement requirements are jointly satisfiable under circuit dependencies and resource constraints before execution.

For property verification, given $\tau_b\le D_b$, we verify $\psi\equiv(\tau_a\le D_b-1)$ for the precedence pair $(a,b)$ and the stronger property $\psi'\equiv(\tau_a\le\hat\tau_a-1)$, which the feasible execution violates. The extended encoding adds only the deadline, which the feasible execution satisfies. All 53 queries for $\psi$ return UNSAT, establishing the property for every feasible execution satisfying the deadline. All 53 queries for $\psi'$ return SAT with counterexamples. This distinguishes universal property guarantees from validation of individual executions.

To evaluate optimality checking, we apply \eqref{eq:bound} to the 48 instances with optimal executions. Since each satisfies the five constructed requirements, its objective value is a candidate bound for both global and constrained optimality. All 48 queries in each case return UNSAT, establishing optimality. We also construct suboptimal feasible candidates by delaying the schedule or an individual gate. All 48 corresponding queries return SAT with better executions. DQC-SMT can therefore independently establish candidate optimality or identify opportunities for further optimization.

To evaluate the identification of conflicting requirements, we combine co-location and separation requirements for the same qubit pair after establishing their individual feasibility. All 53 joint queries return UNSAT. While an UNSAT result establishes that no feasible execution satisfies all imposed requirements, it does not explain which requirements conflict. Proposition~\ref{prop:core} guarantees that the requirements identified by an UNSAT core cannot be satisfied simultaneously under the execution constraints. This allows users to identify and refine conflicting requirements without examining all requirements. Overall, DQC-SMT resolves all 3,479 verification queries reported in Table~\ref{tab:verification}, with 2,229 SAT and 1,250 UNSAT results. The median solver-check time across these queries is 17.94~ms, demonstrating the computational efficiency of DQC-SMT for the evaluated formal verification tasks.

\subsubsection{Communication Cost Property Verification}
We extend the verification evaluation on the same 53 benchmark instances to investigate whether placement requirements establish a bound on the communication component of \eqref{eq:fullopt}. Using the existing cost expressions in \eqref{eq:costexpand}, the property is $\psi\equiv(\sum_{g\in\G}c_g\le B)$, where $B$ is a selected communication cost bound. For each instance, we compare four contexts: the original execution constraints, co-location, separation, and their conjunction. The placement requirements are selected from a feasible execution, and context feasibility is checked before property verification. The experiment includes the communication cost of a feasible execution and other tested integer bounds; the same bound is used when comparing the original and restricted contexts. Algorithm~\ref{alg:verify} in property mode checks $\Phi_{\mathrm{ext}}\land\neg\psi$, rather than minimizing the communication cost.

This experiment records 2,208 solver queries, including feasible execution generation, context feasibility, minimum and maximum communication cost searches, and 652 property checks. All 212 context feasibility checks return SAT. Of the property checks, 395 return SAT and 257 return UNSAT, with no UNKNOWN outcomes; 15 auxiliary minimum-cost search queries return UNKNOWN. Each context contributes 163 property checks. The original context yields 53 UNSAT results, compared with 75 for co-location, 54 for separation, and 75 for their conjunction. For identical instances and cost bounds, adding placement requirements changes 45 property verification outcomes from SAT to UNSAT across 18 instances (22 for co-location, 1 for separation, and 22 for their conjunction). These results demonstrate that additional qubit placement requirements can guarantee communication cost bounds across all feasible executions.

Figure~\ref{fig:commverification} illustrates an instance with two QPUs, computational capacities $(3,2)$, communication capacities $(2,1)$, and horizon eight. Since each remote CNOT consumes one EPR pair with one communication qubit at each endpoint, the smaller communication capacity limits simultaneous remote execution between these two QPUs to one gate. For $B=6$ and $\mathcal R=\emptyset$, Algorithm~\ref{alg:verify} returns SAT in 11.58~ms for $\Phi_{\mathrm{SMT}}\land\neg\psi$. The validated witness has seven remote gates and one local gate, yielding communication cost seven without exceeding endpoint capacities. Adding the co-location requirement $\varphi_5\equiv(p_{q_4}=p_{q_5})$ gives $\Phi_{\mathrm{ext}}=\Phi_{\mathrm{SMT}}\land\varphi_5$. A separate feasibility check returns SAT in 5.80~ms with a validated execution of communication cost six. The property query $\Phi_{\mathrm{ext}}\land\neg\psi$ returns UNSAT in 6.60~ms, establishing that every feasible execution under this requirement satisfies the bound.

\subsection{Discussion}
DQC-SMT integrates distributed quantum circuit optimization and formal verification through a common mathematical representation. By deriving communication resource utilization and costs from qubit placement and gate scheduling, the SMT encoding requires only $|\Q|+|\G|$ independent decision variables, regardless of the architecture and time horizon. This reduction preserves soundness and completeness under the considered execution model. The experiments show that this reduction improves solver performance and optimality certification. The number of constraints and derived expressions, however, still depends on the architecture and scheduling horizon. This compact representation is enabled by the JIT entanglement generation model, which avoids prolonged EPR storage given limited quantum memory and coherence times. Abstracting network routing into architecture-specific communication costs allows the framework to focus on the interaction between circuit dependencies, placement, scheduling, and communication resources.

Unlike existing approaches that primarily focus on DQC optimization \cite{uniq,autocomm2022,qucomm2023,ferrari2023,liu2025}, DQC-SMT integrates optimization and formal verification within a common mathematical framework, enabling the analysis of execution requirements independently of optimization decisions. This integration extends the scope of distributed quantum circuit optimization from finding efficient executions to establishing formal guarantees over all feasible executions under specified architectural and operational requirements. Together with counterexample generation and identification of conflicting requirements, this capability supports the systematic refinement of execution requirements and provides a foundation for automated requirement synthesis, conflict repair, and verification-guided quantum circuit compilation. The communication cost experiments illustrate that placement requirements can exclude violating executions while preserving feasibility, without requiring cost minimization. The current execution model assumes JIT entanglement generation and fixed communication costs. Separating the SMT encoding from the optimization and verification procedures facilitates extensions to heterogeneous quantum architectures, alternative entanglement management strategies, and stochastic communication models. The current guarantees therefore apply to the modeled design-time constraints rather than stochastic runtime behavior.

\section{Conclusion}
We presented DQC-SMT, a unified SMT framework for constrained optimization and formal verification of distributed quantum circuits, and established the correctness of its encoding and algorithms. By deriving communication resource utilization and costs from placement and scheduling variables, the encoding requires only $|\Q|+|\G|$ independent decision variables. Compared with UNIQ, DQC-SMT reduces encoding size and peak memory consumption, achieves a median speedup of $14.19\times$ on the 18 instances solved to optimality by both approaches, and establishes optimality for 32 of 45 scalability instances versus 18 for UNIQ. For 50-qubit circuits, the median relative optimality gap decreases from 35.37\% to 3.92\%.

Formal verification experiments resolve all 3,479 queries across 53 benchmark instances with a median solver-check time of 17.94~ms. Beyond checking feasibility and optimality, DQC-SMT establishes property guarantees, generates counterexamples, and identifies conflicting execution requirements. The communication cost study further demonstrates that additional qubit placement requirements can establish cost bounds across all feasible executions without requiring optimization, changing 45 property verification outcomes from SAT to UNSAT across 18 instances. Future work will investigate stochastic communication networks, verification-guided compilation, and validation on networked quantum hardware.

\begingroup\footnotesize\bibliographystyle{IEEEtran}
\bibliography{reference}\endgroup

\begin{thebibliography}{10}
\providecommand{\url}[1]{#1}
\csname url@samestyle\endcsname
\providecommand{\newblock}{\relax}
\providecommand{\bibinfo}[2]{#2}
\providecommand{\BIBentrySTDinterwordspacing}{\spaceskip=0pt\relax}
\providecommand{\BIBentryALTinterwordstretchfactor}{4}
\providecommand{\BIBentryALTinterwordspacing}{\spaceskip=\fontdimen2\font plus
\BIBentryALTinterwordstretchfactor\fontdimen3\font minus
  \fontdimen4\font\relax}
\providecommand{\BIBforeignlanguage}[2]{{%
\expandafter\ifx\csname l@#1\endcsname\relax
\typeout{** WARNING: IEEEtran.bst: No hyphenation pattern has been}%
\typeout{** loaded for the language `#1'. Using the pattern for}%
\typeout{** the default language instead.}%
\else
\language=\csname l@#1\endcsname
\fi
#2}}
\providecommand{\BIBdecl}{\relax}
\BIBdecl

\bibitem{preskill2018}
J.~Preskill, ``Quantum computing in the {NISQ} era and beyond,''
  \emph{Quantum}, vol.~2, p.~79, 2018.

\bibitem{beals2013}
R.~Beals, S.~Brierley, O.~Gray, A.~W. Harrow, S.~Kutin, N.~Linden, D.~Shepherd,
  and M.~Stather, ``Efficient distributed quantum computing,''
  \emph{Proceedings of the Royal Society A: Mathematical, Physical and
  Engineering Sciences}, vol. 469, no. 2153, p. 20120686, 2013.

\bibitem{caleffi2024}
M.~Caleffi, M.~Amoretti, D.~Ferrari, J.~Illiano, A.~Manzalini, and A.~S.
  Cacciapuoti, ``Distributed quantum computing: A survey,'' \emph{Computer
  Networks}, vol. 254, p. 110672, 2024.

\bibitem{cacciapuoti2020}
A.~S. Cacciapuoti, M.~Caleffi, F.~Tafuri, F.~S. Cataliotti, S.~Gherardini, and
  G.~Bianchi, ``Quantum internet: Networking challenges in distributed quantum
  computing,'' \emph{IEEE Network}, vol.~34, no.~1, pp. 137--143, 2020.

\bibitem{vanmeter2016}
R.~V. Meter and S.~J. Devitt, ``The path to scalable distributed quantum
  computing,'' \emph{Computer}, vol.~49, no.~9, pp. 31--42, 2016.

\bibitem{wehner2018}
S.~Wehner, D.~Elkouss, and R.~Hanson, ``Quantum internet: A vision for the road
  ahead,'' \emph{Science}, vol. 362, no. 6412, p. eaam9288, 2018.

\bibitem{uniq}
H.~Zhong, J.~Shen, L.~Fan, X.~Zhang, H.~Wang, M.~Pan, and Z.~Han, ``{UNIQ}:
  Communication-efficient distributed quantum computing via unified nonlinear
  integer programming,'' \emph{IEEE Journal on Selected Areas in
  Communications}, vol.~44, pp. 6328--6343, 2026.

\bibitem{autocomm2022}
A.~Wu, H.~Zhang, G.~Li, A.~Shabani, Y.~Xie, and Y.~Ding, ``{AutoComm}: A
  framework for enabling efficient communication in distributed quantum
  programs,'' in \emph{Proceedings of the IEEE/ACM International Symposium on
  Microarchitecture (MICRO)}, 2022.

\bibitem{qucomm2023}
A.~Wu, Y.~Ding, and A.~Li, ``{QuComm}: Optimizing collective communication for
  distributed quantum computing,'' in \emph{Proceedings of the 56th Annual
  IEEE/ACM International Symposium on Microarchitecture (MICRO)}, 2023, pp.
  479--493.

\bibitem{andres2019}
P.~Andr\'{e}s-Mart\'{i}nez and C.~Heunen, ``Automated distribution of quantum
  circuits via hypergraph partitioning,'' \emph{Physical Review A}, vol. 100,
  p. 032308, 2019.

\bibitem{clarke1999}
E.~M. Clarke, O.~Grumberg, and D.~A. Peled, \emph{Model Checking}.\hskip 1em
  plus 0.5em minus 0.4em\relax MIT Press, 1999.

\bibitem{biere1999}
A.~Biere, A.~Cimatti, E.~M. Clarke, and Y.~Zhu, ``Symbolic model checking
  without {BDD}s,'' in \emph{Tools and Algorithms for the Construction and
  Analysis of Systems}, ser. Lecture Notes in Computer Science, vol.
  1579.\hskip 1em plus 0.5em minus 0.4em\relax Springer, 1999, pp. 193--207.

\bibitem{barrett2009}
C.~Barrett, R.~Sebastiani, S.~A. Seshia, and C.~Tinelli, ``Satisfiability
  modulo theories,'' in \emph{Handbook of Satisfiability}, ser. Frontiers in
  Artificial Intelligence and Applications.\hskip 1em plus 0.5em minus
  0.4em\relax IOS Press, 2009, vol. 185, pp. 825--885.

\bibitem{z3}
L.~de~Moura and N.~Bj\o{}rner, ``{Z3}: An efficient {SMT} solver,'' in
  \emph{Tools and Algorithms for the Construction and Analysis of Systems},
  ser. Lecture Notes in Computer Science, vol. 4963.\hskip 1em plus 0.5em minus
  0.4em\relax Springer, 2008, pp. 337--340.

\bibitem{bennett1993}
C.~H. Bennett, G.~Brassard, C.~Cr\'epeau, R.~Jozsa, A.~Peres, and W.~K.
  Wootters, ``Teleporting an unknown quantum state via dual classical and
  {Einstein--Podolsky--Rosen} channels,'' \emph{Physical Review Letters},
  vol.~70, no.~13, pp. 1895--1899, 1993.

\bibitem{eisert2000}
J.~Eisert, K.~Jacobs, P.~Papadopoulos, and M.~B. Plenio, ``Optimal local
  implementation of nonlocal quantum gates,'' \emph{Physical Review A},
  vol.~62, p. 052317, 2000.

\bibitem{ferrari2023}
D.~Ferrari, S.~Carretta, and M.~Amoretti, ``A modular quantum compilation
  framework for distributed quantum computing,'' \emph{IEEE Transactions on
  Quantum Engineering}, vol.~4, pp. 1--13, 2023.

\bibitem{mao2023}
Y.~Mao, Y.~Liu, and Y.~Yang, ``Qubit allocation for distributed quantum
  computing,'' in \emph{IEEE Conference on Computer Communications (INFOCOM)},
  2023.

\bibitem{liu2025}
J.~Liu, L.~Fan, Y.~Guo, Z.~Han, and Y.~Wang, ``Co-design of network topology
  and qubit allocation for distributed quantum computing,'' in
  \emph{International Conference on Quantum Communications, Networking, and
  Computing (QCNC)}, 2025, pp. 355--362.

\bibitem{luo2024}
T.-Y. Luo, Y.-Z. Zheng, X.~Fu, and Y.-X. Deng, ``Automatic architecture design
  for distributed quantum computing,'' \emph{Chinese Physics B}, vol.~33,
  no.~12, p. 120302, 2024.

\bibitem{zulehner2019}
A.~Zulehner, A.~Paler, and R.~Wille, ``An efficient methodology for mapping
  quantum circuits to the {IBM QX} architectures,'' \emph{IEEE Transactions on
  Computer-Aided Design of Integrated Circuits and Systems}, vol.~38, no.~7,
  pp. 1226--1236, 2019.

\bibitem{tan2021}
B.~Tan and J.~Cong, ``Optimal qubit mapping with simultaneous gate
  absorption,'' in \emph{IEEE/ACM International Conference on Computer-Aided
  Design}, 2021.

\bibitem{qcalloy}
A.~Ebnenasir, K.~Young, and R.~Stempien, ``Distributing quantum circuits using
  formal methods,'' in \emph{Lecture Notes in Computer Science}, vol.
  15593.\hskip 1em plus 0.5em minus 0.4em\relax Springer, 2025, pp. 11--26.

\bibitem{ying2012}
M.~Ying, ``Floyd--hoare logic for quantum programs,'' \emph{ACM Transactions on
  Programming Languages and Systems}, vol.~33, no.~6, pp. 1--49, 2012.

\bibitem{voqc2023}
K.~Hietala, R.~Rand, L.~Li, S.-H. Hung, X.~Wu, and M.~Hicks, ``A verified
  optimizer for quantum circuits,'' \emph{ACM Transactions on Programming
  Languages and Systems}, vol.~45, no.~3, pp. 1--35, 2023.

\bibitem{sander2025}
A.~Sander, L.~Burgholzer, and R.~Wille, ``Equivalence checking of quantum
  circuits via intermediary matrix product operator,'' \emph{Physical Review
  Research}, vol.~7, p. 023261, 2025.

\bibitem{rossi2006}
F. Rossi, P. van Beek, and T. Walsh, Eds., \emph{Handbook of Constraint Programming}. Elsevier, 2006.

\bibitem{een2003}
N. E\'{e}n and N. S\"orensson, ``An extensible SAT-solver,'' in \emph{Theory and Applications of Satisfiability Testing}, LNCS 2919. Springer, 2004, pp. 502--518.

\bibitem{nuz2015}
N.~Bj\o{}rner, A.-D. Phan, and L.~Fleckenstein, ``{$\nu$Z}: An optimizing {SMT}
  solver,'' in \emph{Tools and Algorithms for the Construction and Analysis of
  Systems}, ser. Lecture Notes in Computer Science, vol. 9035, 2015, pp.
  194--199.

\bibitem{qiskit2024}
A.~Javadi-Abhari, M.~Treinish, K.~Krsulich, C.~J. Wood, J.~Lishman, J.~Gacon,
  S.~Martiel, P.~D. Nation, L.~S. Bishop, A.~W. Cross, B.~R. Johnson, and J.~M.
  Gambetta, ``Quantum computing with {Q}iskit,'' 2024.

\end{thebibliography}

\end{document}